# Swelling-driven rheological transitions in viscoelastic dilute polymer flow through compliant microchannels

Kunal Kumar[1], Suman Chakraborty[1,*]

[1]Department of Mechanical Engineering, Indian Institute of Technology Kharagpur, Kharagpur 721302, India

*Email: suman@mech.iitkgp.ac.in

## ABSTRACT

Swelling of a compliant conduit can modify not only the geometry available to a complex fluid such as a polymer solution, but also the constitutive state of the fluid itself when the wall selectively absorbs the solvent while retaining the polymer. In such systems, fluid viscoelasticity interacts with the compliance of the bounding walls, establishing a dynamic feedback loop between fluid rheology, pressure, and channel geometry. Here, we develop a reduced theory for pressure-driven transport of a dilute polymer solution through a shallow compliant channel whose walls swell by solvent uptake. The fluid is described by the simplified Phan-Thien-Tanner model, with viscosity and relaxation time coupled to the local polymer concentration, while the wall deformation combines swelling-induced closure with pressure-induced elastic opening. Using lubrication theory, we derive a nonlinear diffusion equation that couples solvent absorption, concentration-dependent rheology, swelling, and fluid-pressure-induced wall deformation. An asymptotic solution for weak pressure compliance and weak nonlinear rheology agrees closely with numerical solutions of the reduced governing equation. Two distinct pathways emerge in the analysis: swelling-induced channel collapse raises fluid pressure and amplifies spatial variations in channel height, whereas viscoelastic shear thinning reduces the pressure required to maintain an imposed flow rate, thereby suppressing the spatial variations. Selective solvent uptake provides a second, compositional pathway by enriching the retained polymer and generating spatiotemporally varying rheological properties. The resulting framework identifies the parameter regimes when an initially weak nonlinear rheological response becomes dynamically important as the channel collapses, absorption-induced rheological variation, and their overlap. These findings elucidate the mechano-chemical coupling between solvent transport, evolving rheology, and compliant-wall deformation, providing a rigorous theoretical framework for flow regulation in swelling soft microfluidic systems.

## 1. Introduction

Fluid flow through soft, compliant microchannels governs transport in a range of natural and engineered systems, including biological microcirculation, sap transport in plants, biofluid transport in lab-on-a-chip devices, and flow through porous media (Bruus 2008; Kramer & Modes 2023; Mehboudi & Yeom 2019; Park *et al.* 2021; Squires & Quake 2005). These pathways are characterized by high aspect ratio and micrometre sized channel width, where viscous and surface forces dominate while inertial effects remain negligible (Chakraborty 2010; Raj M *et al.* 2023). In such soft walled flow pathways, the interplay between fluid stresses and the bounding solid regulates fluid transport, which is central to applications in biochemical processing, soft robotics, disease diagnosis, and droplet generation (Koldaeva *et al.* 2022; Polygerinos *et al.* 2017; Raj *et al.* 2016). The deformation of the channel modifies the flow domain and alters the hydraulic resistance, establishing a two-way coupled fluid-structure interaction that yields a nonlinear relationship between flow rate and pressure drop (Hardy *et al.* 2009; Stone & Duprat 2015; Wang & Christov 2019). Such feedback underpins phenomena from nutrient transport in fungal networks (Kramer & Modes 2023), pulsatile blood flow through microcapillaries (M *et al.* 2019; Xu *et al.* 2020), to passive mechanosensitive valves (Box *et al.* 2020). In addition to pressure-induced mechanical deformation, the soft bounding solids can undergo mechano-chemical interactions with the contacting fluid, such as swelling, which can realize spatiotemporal changes in the flow domain, producing markedly different flow behaviour (Dangla *et al.* 2010; González-Estefan *et al.* 2019; Kim *et al.* 2014; Kumar & Chakraborty 2026b; Van De Velde *et al.* 2024).

In compliant channels, fluid pressure alters the dimensions of the flow pathway, which in turn modifies the hydraulic resistance and feeds back into the fluid flow (Christov *et al.* 2018; Elbaz & Gat 2014). This interdependence between flow and hydraulic conductance results in a two-way coupled fluid-structure interaction and can produce a nonlinear relationship between flow rate and pressure drop (Wang & Christov 2019). This feedback mechanism has been exploited to develop passive mechanosensitive flow-control systems (Box *et al.* 2020; Louf *et al.* 2020; Park *et al.* 2021). Extensive experimental and theoretical studies have characterized flow through compliant channels with different geometries, deformation mechanisms, and constitutive laws for the fluid and solid (Christov 2022; Raj & Sen 2016; Wang & Christov 2021). However, these studies have predominantly considered fluid pressure-induced deformation, arising from purely mechanical forcing. Consequently, they do not adequately describe flow through channels undergoing spatiotemporal deformation due to mechano-chemical coupling, such as swelling (Chang *et al.* 2022; Kumar & Chakraborty 2026b; Van De Velde *et al.* 2023).

Swelling introduces a qualitatively different form of boundary evolution. During swelling, a solvent-responsive solid changes the volume by uptake of fluid, so that the moving fluid-solid interface is controlled by transport within the solid as well as by hydrodynamic loading (Li & Tanaka 1990; Tanaka & Fillmore 1979). Fluid uptake by the solid is driven by gradients in the chemical potential of the absorbed fluid, which depend on the mechano-chemical properties of the fluid-solid pair (Bouklas & Huang 2012; Chen *et al.* 2020; Webber & Worster 2023; Yoon *et al.* 2010). The resulting movement of the fluid-solid interface alters the flow domain spatiotemporally, thereby modifying the local flow rate and hydraulic constriction along the channel (Chang & Kim 2020; González-Estefan *et al.* 2019; Kumar & Chakraborty 2026a; Seo *et al.* 2019). Such swelling-induced variation in flow-domain constriction has been exploited to regulate droplet formation in co-flow configurations (González-Estefan *et al.* 2019). The spatiotemporal variation of local fluid velocity and flow-pathway dimensions induced by swelling has also been shown to significantly affect capillary transport in fibrous porous substrates, between pairs of fibres, and in circular capillaries (Kumar & Chakraborty 2026a; Van De Velde *et al.* 2024). In our recent work (Kumar & Chakraborty 2026b), we demonstrated that swelling can produce a non-monotonic evolution of flow along the channel through competition between swelling-induced channel collapse and fluid-pressure-induced enlargement of the flow pathway. Previous work established how competing swelling and local fluid pressure regulates Newtonian flow.

Fluids commonly encountered in biological and microfluidic systems exhibit complex rheological behaviour, such as blood and polymer solutions (Anand & Christov 2021; Christov 2022; Raj M *et al.* 2018). Such fluids exhibit shear-rate-dependent viscosity, with their rheological properties depending on polymer concentration in the solvent; examples include aqueous solutions of polyethylene oxide (PEO), polyvinyl alcohol (PVA), and xanthan gum (Krishnan *et al.* 2010; Laha *et al.* 2025; Phan-Thien & Mai-Duy 2017). Viscoelastic flows through rigid and compliant microchannels have been studied extensively, for a wide range of geometries (Christov 2022; Teodoro *et al.* 2025). In compliant microchannels, the shear-thinning and elastic response of the fluid interact with the mechanical response of the bounding solid, giving rise to complex flow behaviour (Boyko & Stone 2022; Ramos-Arzola & Bautista 2021; Das *et al.* 2026). However, during swelling, the nanoporous bounding walls, such as those made of PDMS or hydrogels, can selectively absorb the Newtonian solvent, while excluding large polymer chains from the solid due to size exclusion or steric hindrance (Axpe *et al.* 2019; Lieleg & Ribbeck 2011; Van Meer *et al.* 2017). Such selective solvent absorption can alter the local polymer concentration and, consequently, the rheological properties of the fluid as flow evolves (Sepulveda *et al.* 2021; Wyatt & Liberatore 2009). This introduces a feedback absent from the Newtonian problem: swelling changes concentration, concentration changes rheological properties, and the resulting rheological response alters the fluid pressure and therefore the wall deformation. This remains particularly relevant in microfluidic applications involving complex fluids, such as polymer solutions.

Here, we consider low Reynolds number flow of a dilute polymer solution through a shallow rectangular microchannel, bounded by soft solid walls, which may swell upon absorbing the fluid. Motivated by microfluidic and biological applications, we consider small flow rates and channel dimensions for which inertial effects are negligible (Shidhore & Christov 2018; Stone & Duprat 2015; Wang & Christov 2019). We therefore employ the lubrication approximation to derive reduced-order flow equations for the compliant, swelling microchannel. For the small deformation ratios considered in this study, we adopt a linear swelling model based on chemical-potential-driven fluid diffusion (Van De Velde *et al.* 2023; Yoon *et al.* 2010), together with the deformation formulation developed in our earlier work (Kumar & Chakraborty 2026b). The fluid is represented by the simplified Phan-Thien-Tanner (sPTT) constitutive model, whose rheological parameters depend on local polymer concentration (John *et al.* 2024; Pinto *et al.* 2020; Teodoro *et al.* 2025). Coupling the reduced-order flow equations with the spatiotemporally evolving channel deformation and fluid rheology yields a nonlinear diffusion equation governing the evolution of the channel height and flow (Kumar & Chakraborty 2026b; Martínez-Calvo *et al.* 2020). We further obtain an approximate analytical solution using regular perturbation method and validate it against numerical solutions of the governing equation. Using this framework, we elucidate how swelling regulates the evolution of viscoelastic flow in a compliant microchannel, with particular emphasis on the coupled effects of fluid rheology and wall compliance mediated by swelling.

The paper is organized as follows. Section § 2 describes the flow configuration. Section § 3 develops the mathematical framework based on the lubrication approximation, the sPTT viscoelastic constitutive model, polymer-concentration-dependent rheological properties, and linear elastic swelling. Combining these effects, we obtain the governing equation for flow evolution along the channel and derive the asymptotic solution. Section § 4 examines the effects of the governing parameters on the spatiotemporal evolution of the flow domain and fluid velocity, following validation of the asymptotic solution. We also construct a regime map identifying distinct parameter regimes corresponding to a viscoelastic transition, absorption-induced rheological variation, and their overlap, governed by viscoelastic strength, collapse ratio, and absorption strength. Finally, section § 5 summarizes the main findings.

## 2. Flow Configuration

We consider low Reynolds number flow of a dilute polymer solution, through a two-dimensional shallow channel. The undeformed half-height of the fluid domain is $h_{0f}$ and length of the channel is $l$, as shown in figure 1. A constant flow rate $q_0$ is imposed at the inlet, and the outlet pressure is set to zero. The channel is bounded by soft solid walls of thickness $h_{0s}$, which are in contact with the fluid on one side and a rigid surface on the other.

We employ $x - y$ Cartesian coordinate system, such that $x$-axis is aligned with the centreline, as shown in figure 1. The fluid velocity field is denoted by $\boldsymbol{v} = (v_x, v_y)$. Upon absorbing fluid, the solid swells and reduces the half-height of the flow domain to $h(x,t) = h_{0f} - \Delta(x,t)$, where $\Delta(x,t)$ is the swelling magnitude, as illustrated in figure 1. The fluid rheology is governed by the sPTT constitutive relation, detailed in section § 3.1, with rheological parameters that depend on local polymer concentration. As the flow rate varies along the channel, solvent absorption can alter the local polymer concentration and, consequently, the rheological parameters, as described in § 3.2. This coupling between polymer concentration, fluid rheology, and flow evolution is therefore incorporated into the model.

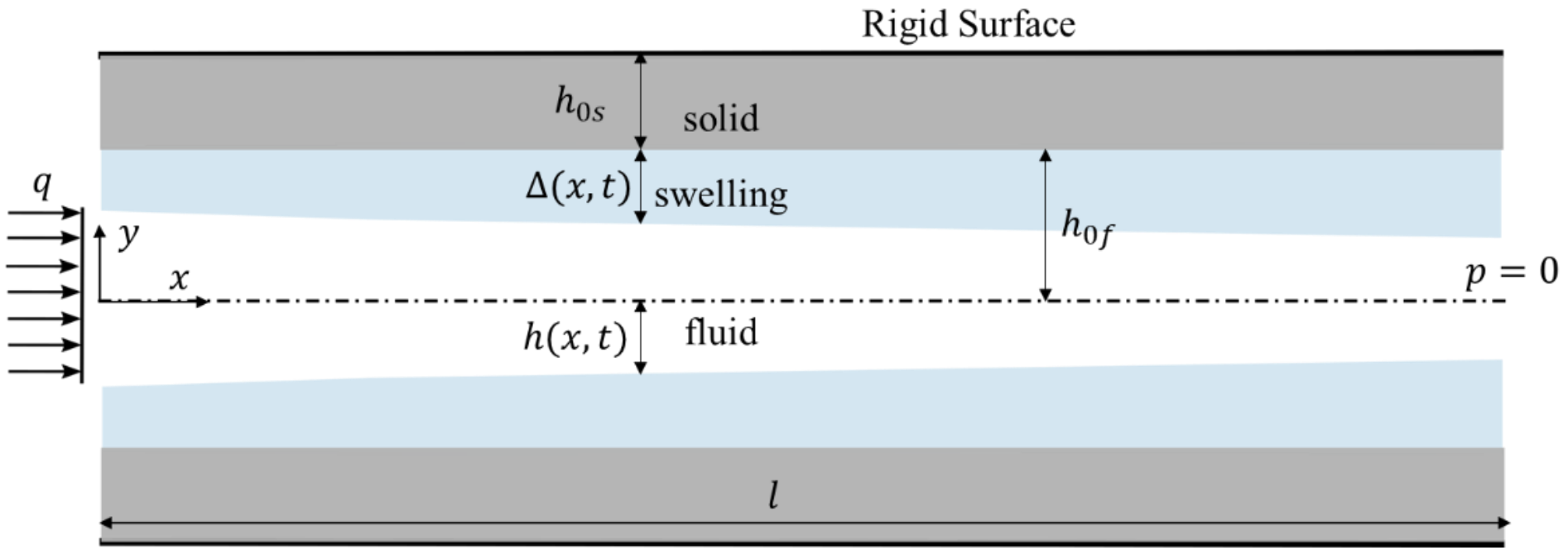

FIGURE 1. Flow configuration. A dilute sPTT polymer solution is driven through a shallow compliant channel at prescribed inlet flow rate. Selective solvent uptake swells the bounding solid and reduces the fluid domain height, while the hydrodynamic pressure produces an opposing elastic opening. Polymer exclusion from the wall couples the local liquid flow rate to polymer concentration dependent fluid rheology.

The channel geometry is motivated by shallow rectangular microfluidic configurations. Accordingly, the channel is assumed to be shallow and the bounding solid walls thin, such that $h_{0f} \ll l$, and $h_{0s} \ll l$. In addition to the low Reynolds number assumption, we restrict the maximum solid deformation to $\lesssim 10\%$, for which the linear deformation model described in section § 3.3 remains applicable. These assumptions permit a lubrication reduction of the fluid equations and a linear elastic description of pressure-induced wall deformation while allowing an appreciable reduction of the fluid domain upon swelling.

## 3. Mathematical Formulation

### *3.1. Lubrication Reduction and sPTT flow formulation*

We consider the unsteady flow of a viscoelastic fluid through an evolving channel, with velocity field $\boldsymbol{v} = (v_x, v_y)$, governed by the continuity and Navier-Stokes momentum equations-

$$\boldsymbol{\nabla} \cdot \boldsymbol{v} = \mathbf{0} \tag{3.1a}$$

$$\rho_f [\frac{\partial \boldsymbol{v}}{\partial t} + \boldsymbol{v} \cdot \boldsymbol{\nabla} \boldsymbol{v}] = -\nabla p + \boldsymbol{\nabla} \cdot \boldsymbol{\tau} \tag{3.1b}$$

where $\rho_f$ is the fluid density, $p$ is the fluid pressure, and $\boldsymbol{\tau}$ is the viscous stress tensor. For the present two-dimensional flow, the governing equation, eqn. (3.1), can be written in component form as-

$$\frac{\partial v_x}{\partial x} + \frac{\partial v_y}{\partial y} = 0 \tag{3.2a}$$

$$\rho_f [\frac{\partial v_x}{\partial t} + v_x \frac{\partial v_x}{\partial x} + v_y \frac{\partial v_x}{\partial y}] = -\frac{\partial p}{\partial x} + \frac{\partial \tau_{xx}}{\partial x} + \frac{\partial \tau_{xy}}{\partial y} \tag{3.2b}$$

$$\rho_f [\frac{\partial v_y}{\partial t} + v_x \frac{\partial v_y}{\partial x} + v_y \frac{\partial v_y}{\partial y}] = -\frac{\partial p}{\partial y} + \frac{\partial \tau_{xy}}{\partial x} + \frac{\partial \tau_{yy}}{\partial y} \tag{3.2c}$$

where, $\tau_{ij}$ denotes the components of the stress tensor.

We nondimensionalize equation (3.2) using the characteristic scales: $X = \frac{x}{l}, Y = \frac{y}{h_{0f}}, V_X = \frac{v_x}{v_0}, V_Y = \frac{v_y}{h_{0f}/t_s}, P = \frac{p}{p_0}, \Gamma_{ij} = \frac{\tau_{ij}}{\tau_c}$ and $T = \frac{t}{t_s}$, where $v_0 = \frac{q}{h_{0f}}, \tau_c = \frac{\eta_0 v_0}{h_{0f}}$, $p_0$ is the pressure scale, and $t_s$ is the characteristic swelling time. Since the transverse fluid velocity is induced by fluid absorption into the swelling solid, the velocity scale in the $y$-direction is chosen as $h_{0f}/t_s$. The pressure scale $p_0$ is obtained by balancing the pressure-gradient and viscous terms in the $x$-momentum equation (3.2*b*), yielding $p_0 = \frac{l v_0 \eta_0}{h_{0f}^2}$. Using these scaling, the set of governing eqns. (3.2*a-c*) can be written in the non-dimensional form as:

$$\frac{\partial V_X}{\partial X} + St \frac{\partial V_Y}{\partial Y} = 0 \tag{3.3a}$$

$$ReSt \frac{\partial V_X}{\partial T} + ReSt \frac{\Delta}{h_{0f}} V_X \frac{\partial V_X}{\partial X} + ReSt \frac{\Delta}{h_{0f}} V_Y \frac{\partial V_X}{\partial Y} = -\frac{\partial P}{\partial X} + \epsilon \frac{\partial \Gamma_{XX}}{\partial X} + \frac{\partial \Gamma_{XY}}{\partial Y} \tag{3.3b}$$

$$\begin{aligned} \epsilon^2 ReSt^2 \frac{\Delta}{h_{0f}} \frac{\partial V_Y}{\partial T} + \epsilon^2 ReSt \frac{\Delta}{h_{0f}} V_X \frac{\partial V_Y}{\partial X} + \epsilon^2 ReSt^2 (\frac{\Delta}{h_{0f}})^2 V_Y \frac{\partial V_Y}{\partial Y} \\ = -\frac{\partial P}{\partial Y} + \epsilon^2 \frac{\partial \Gamma_{XY}}{\partial X} + \epsilon \frac{\partial \Gamma_{YY}}{\partial Y} \end{aligned} \tag{3.3c}$$

where, $\epsilon = \frac{h_{0f}}{l} \ll 1$ is channel aspect ratio, and $Re = \epsilon Re^*$ is the modified Reynolds number, with $Re^* = \frac{\rho_f v_0 h_{0f}}{\eta_0}$. For the microfluidic configurations considered here, the channel height, $h_{0f} \sim O(\mu m)$, and channel length, $l \sim O(cm)$, therefore, the aspect ratio, $\epsilon \ll 1$, and, modified Reynolds number, $Re \ll 1$ (see table 2), are sufficiently small that inertial effects are negligible compared with the pressure-gradient and viscous-stress terms. The Strouhal number, which characterizes the ratio of the flow time scale, $t_f = l/v_0$, to the swelling time scale, $t_s$, and is defined as $St = t_f/t_s = l/v_0 t_s$. The Strouhal number therefore quantifies the influence of swelling-induced absorption on the flow field.

An order-of-magnitude analysis of equation (3.3*c*) retaining the leading-order terms, gives $\frac{\partial P}{\partial Y} \approx 0 + O(\epsilon)$ for $\epsilon \ll 1$. Thus, the pressure is uniform across the channel height and varies only along the channel length, i.e., $P \approx P(X, T)$. Similarly, the leading-order $X$-momentum equation (3.3*b*) reduces to

$$\frac{\partial P}{\partial X} = \frac{\partial \Gamma_{XY}}{\partial Y} \tag{3.4}$$

It should be noted here that the unsteady terms in eqn. (3.3) has been neglected based on order-of-magnitude estimation as $ReSt \ll 1$. This approximation, however, may not remain valid when $St \gg 1$, which can overturn the combined effect of $ReSt$, even if $Re \ll 1$ continues to hold. In the present study, we restrict the analysis to $St \lesssim 1$, consistent with the flow and swelling properties relevant to the microfluidic configurations listed in tables 1 and 2. The leading-order transverse momentum balance makes the pressure uniform across the gap, while the axial balance reduces to the lubrication form. The neglected unsteady inertial contributions remain asymptotically small over the parameter range considered. Although explicit time-derivative terms do not appear in the $X$-momentum equation (3.4), time dependence enters through evolving boundary conditions, as the fluid domain evolves due to the swelling-induced deformation.

The dilute polymer solution is described by the simplified Phan-Thien-Tanner (sPTT) constitutive relation (Oliveira & Pinho 1999; Thien & Tanner 1977)-

$$f(\tau_{kk})\boldsymbol{\tau} + \lambda \left[\frac{D\boldsymbol{\tau}}{Dt} - \{(\boldsymbol{\nabla v})^T \cdot \boldsymbol{\tau} + \boldsymbol{\tau} \cdot \boldsymbol{\nabla v}\}\right] = \eta(\boldsymbol{\nabla v} + (\boldsymbol{\nabla v})^T) \tag{3.5}$$

where, $f(\tau_{kk}) = 1 + \frac{\varepsilon \lambda}{\eta} \tau_{kk}$, $\tau_{kk} = \tau_{xx} + \tau_{yy}$ is the trace of the two-dimensional stress tensor, $\varepsilon$ is the extensibility parameter associated with the shear-thinning response of the fluid, $\lambda$ is the relaxation time, and $\eta$ is the total viscosity of the fluid. For the present two-dimensional flow, equation (3.5) can be expanded as-

$$f(\tau_{kk})\tau_{xx} + \lambda \left[\frac{\partial \tau_{xx}}{\partial t} + v_x \frac{\partial \tau_{xx}}{\partial x} + v_y \frac{\partial \tau_{xx}}{\partial y} - 2\left\{\frac{\partial v_x}{\partial x} \tau_{xx} + \frac{\partial v_x}{\partial y} \tau_{xy}\right\}\right] = 2\eta \frac{\partial v_x}{\partial x} \tag{3.6a}$$

$$f(\tau_{kk})\tau_{yy} + \lambda \left[\frac{\partial \tau_{yy}}{\partial t} + v_x \frac{\partial \tau_{yy}}{\partial x} + v_y \frac{\partial \tau_{yy}}{\partial y} - 2\left\{\frac{\partial v_y}{\partial x} \tau_{xy} + \frac{\partial v_y}{\partial y} \tau_{yy}\right\}\right] = 2\eta \frac{\partial y}{\partial y} \tag{3.6b}$$

$$f(\tau_{kk})\tau_{xy} + \lambda \left[\frac{\partial \tau_{xy}}{\partial t} + v_x \frac{\partial \tau_{xy}}{\partial x} + v_y \frac{\partial \tau_{xy}}{\partial y} - \frac{\partial v_y}{\partial x} \tau_{xx} - \frac{\partial v_x}{\partial y} \tau_{yy}\right] = \eta \left(\frac{\partial v_x}{\partial y} + \frac{\partial v_y}{\partial x}\right) \tag{3.6c}$$

We normalize equations (3.6*a-c*) using the previously defined scales together with the rheological scales- $\Lambda = \frac{\lambda}{\lambda^*}$, and $\overline{\eta} = \frac{\eta}{\eta_0}$, where $\lambda^*$ is the relaxation time scale at the critical overlap concentration, $c^*$, and $\eta_0$ is the solvent viscosity corresponding to zero polymer concentration. Since the rheological properties $\Lambda(c)$ and $\overline{\eta}(c)$ depend on the local polymer concentration $c(X, Y, T)$, they can vary spatiotemporally as selective solvent absorption into the solid walls modifies the polymer concentration. In the present study, the polymer solution remains dilute, such that the local polymer concentration remains below the critical overlap concentration $c^*$.

Using these scaling, equations (3.6*a-c*) become

$$\Lambda\left[\begin{array}{c} f(\Gamma_{kk})\Gamma_{XX} + \\ t_r \frac{\partial \Gamma_{XX}}{\partial T} + \epsilon Wi\, V_X \frac{\partial \Gamma_{XX}}{\partial X} + t_r \frac{\Delta}{h_{0f}} V_Y \frac{\partial \Gamma_{XX}}{\partial Y} \\ -2\{t_r \frac{\Delta}{h_{0f}} \Gamma_{XX} \frac{\partial V_X}{\partial X} + Wi\, \Gamma_{XY} \frac{\partial V_X}{\partial Y}\} \end{array}\right] = 2\frac{\Delta}{h_{0f}} \epsilon St\, \overline{\eta} \frac{\partial V_X}{\partial X} \tag{3.7a}$$

$$\Lambda\left[\begin{array}{c} f(\Gamma_{kk})\Gamma_{YY} + \\ t_r \frac{\partial \Gamma_{YY}}{\partial T} + \epsilon Wi\, V_X \frac{\partial \Gamma_{YY}}{\partial X} + t_r \frac{\Delta}{h_{0f}} V_Y \frac{\partial \Gamma_{YY}}{\partial Y} \\ -2\{\epsilon t_r \frac{\Delta}{h_{0f}} \Gamma_{XY} \frac{\partial V_Y}{\partial X} + t_r \frac{\Delta}{h_{0f}} \Gamma_{YY} \frac{\partial V_Y}{\partial Y}\} \end{array}\right] = 2\frac{\Delta}{h_{0f}} \epsilon St\, \overline{\eta} \frac{\partial Y}{\partial Y} \tag{3.7b}$$

$$\Lambda\left[\begin{array}{c} f(\Gamma_{kk})\Gamma_{XY} + \\ t_r \frac{\partial \Gamma_{XY}}{\partial T} + \epsilon Wi\, V_X \frac{\partial Y}{\partial X} + t_r \frac{\Delta}{h_{0f}} V_Y \frac{\partial \Gamma_{XY}}{\partial Y} \\ -\epsilon t_r \frac{\Delta}{h_{0f}} \Gamma_{XX} \frac{\partial V_Y}{\partial X} - Wi\, \Gamma_{YY} \frac{\partial V_X}{\partial Y} \end{array}\right] = \overline{\eta}\left(\frac{\partial V_X}{\partial Y} + \epsilon^2 St \frac{\Delta}{h_{of}} \frac{\partial V_Y}{\partial X}\right) \tag{3.7c}$$

where, $Wi = \frac{\lambda^* v_0}{h_{0f}}$ is the Weissenberg number based on critical relaxation time, and the factor $f(\Gamma_{kk})$ is defined as:

$$f(\Gamma_{kk}) = 1 + \frac{\varepsilon \Lambda}{\overline{\eta}} Wi(\Gamma_{XX} + \Gamma_{YY}) \tag{3.7d}$$

Here, $t_r \equiv \frac{\lambda}{t_s}$ represents the ratio of the viscoelastic relaxation time to the swelling time scale. For the dilute polymer solutions considered here, the relaxation and swelling time scales $\lambda \sim O(10^{-3}\ s)$ and $t_s \sim O(10^2\ s)$ (Dangla *et al.* 2010; Van De Velde *et al.* 2023; Yoon *et al.* 2010), resulting in $t_r \sim O(10^{-5}) \ll 1$. Consequently, the leading sPTT contribution in the reduced axial flow appears through nonlinear shear thinning rather than through an independent slow elastic-memory mode. Under this limit, equations (3.7*a-d*) reduce to:

$$f(\Gamma_{kk})\Gamma_{XX} - 2\Lambda Wi\, \Gamma_{XY} \frac{\partial V_X}{\partial Y} = 0 + O(t_r, \epsilon) \tag{3.8a}$$

$$f(\Gamma_{kk})\Gamma_{YY} = 0 + O(t_r, \epsilon) \tag{3.8b}$$

$$f(\Gamma_{kk})\Gamma_{XY} - \Lambda Wi\ \Gamma_{YY}\frac{\partial V_X}{\partial Y} = \overline{\eta}\frac{\partial V_X}{\partial Y} + O(t_r, \epsilon) \tag{3.8c}$$

$$f(\Gamma_{kk}) = 1 + \frac{\varepsilon\Lambda}{\overline{\eta}} Wi\Gamma_{XX} \tag{3.8d}$$

The shear-stress component $\Gamma_{XY}$ can be obtained by integrating eqn. (3.4) and applying the centreline symmetry condition: $\Gamma_{XY(Y=0)} = 0$, giving:

$$\Gamma_{XY} = \frac{\partial P}{\partial X} Y \tag{3.9}$$

Substituting the expression for $\partial V_X/\partial Y$ from eqn. (3.8*c*) in eqn. (3.8*a*), together with $\Gamma_{YY} = 0$ from eqn. (3.8*b*), yields the normal stress-

$$\Gamma_{XX} = 2Wi\frac{\Lambda}{\overline{\eta}}\Gamma_{XY}^2 \tag{3.10}$$

Substitution of equation (3.10) into equation (3.8*d*) gives $f(\Gamma_{kk})$ in terms of $\Gamma_{XY}$. Combining this result with equation (3.8*c*) and the relation for $\Gamma_{xy}$ given by equation (3.9) yields:

$$[1 + 2\varepsilon Wi^2(\frac{\Lambda}{\overline{\eta}}\frac{\partial P}{\partial X}Y)^2](\frac{\partial P}{\partial X}Y) = \overline{\eta}\frac{\partial V_X}{\partial Y} \tag{3.11}$$

which can be rearranged to obtain the relation between the pressure gradient and $V_X$:

$$\frac{\partial V_X}{\partial Y} = \frac{1}{\overline{\eta}}\frac{\partial P}{\partial X}Y + 2\varepsilon Wi^2(\frac{\Lambda^2}{\overline{\eta}^3})(\frac{\partial P}{\partial X}Y)^3 \tag{3.12}$$

Here, both $\Lambda$ and $\overline{\eta}$ depend on the local polymer concentration $c$. Because the polymer concentration may vary spatiotemporally as a result of selective solvent absorption, the local rheological response of the fluid also evolves in space and time. It should be noted here that, in the present lubrication limit, the influence of the sPTT constitutive response enters the axial flow primarily through the shear-thinning contribution, while elastic memory effects do not generate an independent temporal relaxation mode.

The axial velocity $V_X$ varies along the channel because fluid is absorbed into the swelling bounding walls. The resulting spatiotemporal variation of the flow rate is obtained by integrating the continuity equation (3.3*a*) along the $Y$-direction, yielding-

$$\frac{\partial Q}{\partial X} + 2St\ V_Y(X, Y = H, T) = 0 \tag{3.13}$$

where we have used the definition of flow rate $Q = 2\int_0^{H(X,T)} V_X dY$, the no-slip condition at the walls: $V_X(Y = H) = 0$, and the centreline symmetry condition: $V_Y(Y = 0) = 0$. The quantity $V_Y(X, Y = H, T)$ represents the net fluid velocity normal to the wall and is given by the algebraic sum of the velocity associated with fluid absorption into the wall and that associated with wall deformation rate, $V_{Y_{\pm H(X,T)}} = \pm(V_{abs} + \partial H/\partial T)$. Here, the absorption velocity $V_{abs} = -\alpha\frac{\partial H}{\partial T}$ is proportional to the swelling rate, with $\alpha$ denoting the proportionality constant, termed the absorption ratio (Chang *et al.* 2022). The negative sign indicates that fluid absorption and wall swelling occur in opposite directions. Thus, the net wall-normal velocity is given by $V_Y(X, Y = H, T) = (1 - \alpha)\frac{\partial H}{\partial T}$. Substitution into equation (3.13) gives the spatiotemporal variation of the flow rate along the channel due to swelling and fluid absorption into the bounding walls,

$$\frac{\partial Q(X,T)}{\partial X} + 2St(1-\alpha)\frac{\partial H}{\partial T} = 0 \tag{3.14}$$

Integration along the channel length then gives the spatiotemporal evolution of the flow rate,

$$Q(X,T) = 1 - 2St(1-\alpha)\frac{\partial H}{\partial T}X \tag{3.15}$$

using inlet flow rate $Q_{in} = Q(X = 0, T) = 1$.

Using the definition of mean velocity: $\langle V_X \rangle = Q/2H$, the axial variation of the mean velocity becomes

$$\langle V_X \rangle = \frac{V_{in}(T)}{\overline{H}(X,T)} \left[1 - 2St(1-\alpha)\frac{\partial H}{\partial T}X\right]. \tag{3.16}$$

where $V_{in} = 1/2H(0,T)$ is the inlet mean velocity and $\overline{H}(X,T) = H(X,T)/H(0,T)$ is the channel height scaled with inlet channel height at same time $T$.

The evolution of the flow is therefore governed by the coupled dependence of the flow domain, fluid pressure, flow rate, and fluid rheology. Specifically, the local deformation of the flow domain depends on the fluid pressure, while the pressure depends on the local flow rate, channel geometry, and rheological properties. Because the solvent component of the dilute polymer solution is selectively absorbed into the solid walls, the local polymer concentration can vary spatiotemporally, thereby modifying the rheological response and, consequently, the evolution of the flow.

## *3.2. Polymer concentration variation and evolving rheology*

The solutes used to prepare viscoelastic fluids, such as polyethylene oxide (PEO), polyvinyl alcohol (PVA), and xanthan gum, are long-chain polymers. The size of these polymer chains can be orders of magnitude larger than the nanometre-scale pores present in swelling materials used in microfluidic systems, such as PDMS and hydrogels. Consequently, the polymer chains are unable to enter the solid, whereas the Newtonian solvent can be selectively absorbed (Axpe *et al.* 2019; Lieleg & Ribbeck 2011). The fluid-solid interface therefore acts as a selectively permeable boundary, allowing solvent absorption while retaining the polymer chains. This selective transport can produce spatial variations in polymer concentration along the channel, thereby modifying the local fluid rheology and flow behaviour (Moreau *et al.* 2016).

For the quasi-steady flow considered in § 3.1, the polymer concentration is governed by the advection-diffusion equation,

$$\frac{\partial (v_x c)}{\partial x} + \frac{\partial (v_y c)}{\partial y} = D_p \left(\frac{\partial^2 c}{\partial x^2} + \frac{\partial^2 c}{\partial y^2}\right) \tag{3.17}$$

where, $D_p$ is the polymer diffusion coefficient. Upon integrating equation (3.17) along the across the channel height, i.e., along $y$-direction, yields-

$$\frac{\partial}{\partial x}\int_0^h (v_x c)dy + (v_y c)\Big|_0^h = D_p \left(\frac{\partial c}{\partial y}\right)_0^h \tag{3.18}$$

where Leibniz's integral rule has been used. Owing to the small channel aspect ratio $\epsilon \ll 1$, diffusion in the axial direction can be neglected compared with transverse diffusion. Since the solid walls are impermeable to the polymer chains, conservation of polymer mass requires the axial polymer flux to remain invariant along the channel, yielding $\frac{\partial}{\partial x}\int_0^h (v_x c)dy = 0$.

The characteristic transverse fluxes associated with the swelling-induced velocity and polymer diffusion scale as $(v_y c)|_0^h \sim \frac{h_{0f}}{t_s} \langle c \rangle$ and $D_p (\frac{\partial c}{\partial y})_0^h \sim D \frac{c'}{h_{0f}}$, respectively, where $\langle c \rangle = \frac{1}{h} \int_0^h c dy$ is the cross-sectionally averaged polymer concentration and $c' = c - \langle c \rangle$. Equating these scales gives

$$\frac{c'}{\langle c \rangle} \sim \frac{h_{0f}^2}{t_s D_p} = \frac{h_{0f}^2 / D_p}{t_s} \tag{3.19}$$

which represents the ratio of the polymer diffusion time scale across the channel height to the swelling time scale. Using the physically relevant parameters listed in table 1-$h \sim 10^{-5}\ m, D_p \sim 10^{-10}\ m^2/s, t_s \sim 10^2\ s$, yielding $\frac{c'}{\langle c \rangle} \sim 10^{-2} \ll 1$. Thus, variations in polymer concentration across the channel height can be neglected, giving $c = c(x, t) = \langle c \rangle (x, t)$. Physically, transverse diffusion is sufficiently rapid to homogenize the polymer concentration across the channel and suppress concentration gradients generated by polymer transport towards the walls due to the cross-stream velocity $V_Y$ associated with solvent absorption.

Conservation of polymer mass along the $x$-direction then implies that $\frac{\partial}{\partial x} \int_0^h v_x c\ dy = 0$, yielding mass flow rate of polymer, $Q(X, T) \langle c \rangle$ remains constant along the channel. Hence, the polymer concentration at any axial location is given by-

$$c(X, T) = \langle c \rangle (X, T) = \frac{c_{in}}{Q(X, T)} \tag{3.20}$$

where $c_{in}$ in the polymer concentration at the inlet, which is fixed by the reservoir supplying the channel, and $Q(X, T)$ is the flow rate, using inlet flow rate $Q_{in} = 1$. The relation given by eqn. (3.20) can also be obtained through a more formal analysis, presented in Appendix A.

Since transverse variations in polymer concentration are negligible, the total viscosity $\overline{\eta} = \overline{\eta}(X, T)$, and relaxation time, $\Lambda = \Lambda(X, T)$, are also uniform across the channel height. However, both quantities evolve along the channel and in time according to the local polymer concentration $c$. For polymer solutions, the dependence of relaxation time, $\lambda$, and viscosity, $\eta$, on polymer concentration can be empirically expressed as: $\lambda = \lambda^* (c/c^*)^{e_1}$ and $\eta = \eta_0 (1 + c/c^*)^{e_2}$, where $c^*$ is the critical overlap concentration, corresponding to the transition from the dilute to the overlap regime, and $e_1$ and $e_2$ are empirical constants. In the absence of polymer, i.e., $c = 0$, the fluid reduces to the Newtonian solvent, with $\lambda = 0$ and $\eta = \eta_0$. In the limit of dilute solutions, $c/c^* \ll 1$, the relation for viscosity can be simplified to $\eta \approx \eta_0 (1 + e_2 \frac{c}{c^*})$. Experimental measurements indicate that, in the dilute regime, i.e., $c < c^*$, the parameters $e_1$ and $e_2$ lie within the range $0.5 - 1.5$ (Mayoral *et al.* 2022; Wyatt & Liberatore 2009).

For mathematical simplicity, we adopt $e_1 = 1$ throughout the dilute-polymer regime. The concentration-dependent relaxation time and viscosity then reduce to: $\Lambda = c_R \frac{c}{c_{in}}$ and $\overline{\eta} = (1 + e_2 c_R \frac{c}{c_{in}})$. Here, $c_R \equiv \frac{c_{in}}{c^*} < 1$ ensures the polymer solution is dilute at the inlet, while $c/c_{in}$ quantifies the variation in concentration along the flow direction, as solvent is absorbed by the solid walls. Substituting equation (3.20) into these expressions gives:

$$\overline{\eta} = 1 + \frac{e_2 c_R}{Q} \text{ and } \Lambda = \frac{c_R}{Q} \tag{3.21}$$

Because the polymer concentration varies only along the channel length, the rheological properties, namely viscosity, $\overline{\eta}$, and relaxation time, $\Lambda$, likewise vary only in the axial direction. Exploiting this axial dependence and the invariance of these properties across the channel height, equation (3.12) can be integrated across the channel using the no-slip condition at the walls, $V_X(Y = H) = 0$, to obtain:

$$Q(X,T) = \frac{2}{3}\frac{GH^3}{\overline{\eta}} + \frac{4}{5}\, \varepsilon Wi^2 \left(\frac{\Lambda^2}{\overline{\eta}^3}\right) G^3H^5 \tag{3.22}$$

where $G = -\frac{\partial P}{\partial X}$ is the driving pressure gradient. The equation (3.22) demonstrates the nonlinear dependence of flow rate on the local pressure gradient, which is itself coupled to the evolving flow rate, channel height, and fluid rheology.

## *3.3. Fluid-Structure Interaction*

Swelling of the bounding solid reduces the channel height and consequently increases the fluid pressure in the channel, while the inlet flow rate is held constant. Equation (3.22) indicates a nonlinear relationship between the axial flow rate, pressure gradient, and channel height. In the present system, the channel height evolves due to both swelling and fluid pressure, which in turn modifies the pressure gradient. This mutual dependence establishes a coupled fluid-structure system. In the limit of linear deformation, the spatiotemporal evolution of the channel height can be expressed as the algebraic sum of the deformations of the bounding solid due to swelling and fluid pressure. Following Kumar & Chakraborty (2026b), this relation is given by-

$$H(X,T) = A(T) + B(T)P(X,T) \tag{3.23}$$

Here, $A(T) = 1 - \frac{\Delta}{h_{0f}} = 1 - \beta\mathcal{F}_n(T)$ represents the residual channel height upon swelling of the bounding solids, based on swelling kinetics, where $\Delta$ is the time-dependent swelling magnitude, and $\beta = \frac{\Delta_{s,\infty}}{h_{0f}}$ is the collapse ratio, defined as the ratio of the swelling amplitude, $\Delta_{s,\infty}$, to the initial channel half-height, $h_{0f}$. The function $\mathcal{F}_n(T)$ is given by-

$$\mathcal{F}_n(T) = 1 - \sum_{k=0}^{n} \frac{8}{\pi^2(2k+1)^2} \exp[-(2k+1)^2T] \tag{3.24}$$

Ideally, the summation in eqn. (3.24) extends to $n = \infty$. However, the series converges rapidly, and truncating it after five terms, i.e., $A(T) = 1 - \beta\mathcal{F}_5(T)$, provides sufficient accuracy (Kumar & Chakraborty 2026b). The second term on the right-hand side of equation (3.23) represents the deformation induced by fluid pressure. This pressure-induced deformation is dependent on the coefficient $B(T) = \varrho(\beta\mathcal{F}_5(T) + \mathscr{r})$, where $\varrho = \frac{p_0}{\lambda+2G}$ is the compliance parameter. Here, $\lambda$ and $G$ denote Lamé’s first parameter and shear modulus, respectively, $p_0 = \frac{lv_0\eta_0}{h_{0f}^2}$ is the pressure scale defined earlier, and $\mathscr{r} = h_{0s}/h_{0f}$ represents the ratio of the initial solid thickness to the fluid-domain half-height.

The present study is restricted to linear deformation of the solid walls, therefore, $\Delta/h_{0s} = \beta/\mathscr{r} \lesssim 10\,\%$. Equation (3.23) further assumes that the solid responds instantaneously to changes in fluid pressure. The validity of this assumption can be assessed by comparing the characteristic time scales associated with elastic deformation, and fluid flow. For the range of parameters relevant to microfluidic systems listed in table 1, the elastic deformation time scale, $t_d \sim \sqrt{\frac{\rho_s h_{0s}^2}{E}} \sim 10^{-4}\ s$, is much smaller than the flow time scale, $t_f \sim 10^1\ s$. Since, $t_d \ll t_f$, the solid reaches mechanical equilibrium significantly faster than the fluid evolves. Therefore, the elastic response of the bounding walls to the fluid pressure can be reasonably assumed to be instantaneous.

## *3.4. Coupled governing equation*

The preceding subsections establish the coupling between fluid flow, polymer concentration, fluid rheology, and deformation of the bounding solid due to swelling and fluid pressure. Equation (3.22) relates the flow rate to the local rheological parameters, which depend on $1/Q$ through equation (3.21). From equation (3.15), $\frac{1}{Q} \approx 1 + k(T)$, where $k = 2St(1-\alpha)\frac{\partial H}{\partial T}X \lesssim O(10^{-1})$ characterizes the strength of solvent absorption and its effect on the variation of flow velocity along the channel. Combining this relation with equation (3.21) gives the rheological parameters appearing in equation (3.22) as-

$$\frac{1}{\overline{\eta}} = \frac{1}{1+e_2 c_R}\left[1 - \frac{e_2 c_R k}{1+e_2 c_R}\right] \tag{3.25a}$$

$$\frac{\Lambda^2}{\overline{\eta}^3} = \frac{c_R^2(1+2k)}{(1+e_2 c_R)^3}\left[1 - \frac{3e_2 c_R k}{1+e_2 c_R}\right] \tag{3.25b}$$

Substitution of these expressions into equation (3.22) yields the flow rate in the form-

$$Q = \frac{2}{3}\frac{GH^3}{1+e_2 c_R}\left[1 - \frac{e_2 c_R k}{1+e_2 c_R}\right] + \frac{4}{5}\frac{c_R^2 \varepsilon Wi^2(1+2k)}{(1+e_2 c_R)^3}G^3H^5\left[1 - \frac{3e_2 c_R k}{1+e_2 c_R}\right] \tag{3.26}$$

It is useful to note that $c_R Wi = \frac{\lambda_{in} v_0}{h_{0f}}$, where $c_R \lambda_0 = \lambda_{in}$, is the Weissenberg number $Wi_{in} = c_R Wi$ based on the relaxation time corresponding to the inlet polymer concentration $c = c_{in}$. From equation (3.23), the pressure gradient can be related to the spatial gradient of the channel height as $G = -\frac{\partial P}{\partial X} = -\frac{1}{B(T)}\frac{\partial H(X,T)}{\partial X}$. Consequently, the flow rate, $Q(X,T)$, can be expressed directly in terms of the half-channel height, $H(X,T)$, as-

$$Q(X,T) = -\frac{2}{3}\frac{H^3}{1+e_2 c_R}\frac{1}{B}\frac{\partial H}{\partial X}\left[1 - \frac{e_2 c_R k}{1+e_2 c_R}\right] - \frac{4}{5}\frac{\varepsilon Wi_{in}^2(1+2k)}{(1+e_2 c_R)^3}\frac{H^5}{B^3}\left(\frac{\partial H}{\partial X}\right)^3\left[1 - \frac{3e_2 c_R k}{1+e_2 c_R}\right] \tag{3.27}$$

Substituting equation (3.27) into the mass-conservation equation (3.14) yields the nonlinear governing equation for the evolution of the half-channel height $H(X,T)$:

$$\frac{\partial}{\partial X}\left[\frac{2}{3}\frac{H^3}{1+e_2 c_R}\frac{1}{B}\frac{\partial H}{\partial X}\left(1 - \frac{e_2 c_R k}{1+e_2 c_R}\right) + \frac{4}{5}\frac{\varepsilon Wi_{in}^2(1+2k)}{(1+e_2 c_R)^3}\frac{H^5}{B^3}\left(\frac{\partial H}{\partial X}\right)^3\left(1 - \frac{3e_2 c_R k}{1+e_2 c_R}\right)\right] = 2St(1-\alpha)\frac{\partial H}{\partial T} \tag{3.28}$$

The governing equation is subject to the initial condition: $H(X,0) = 1$, and the following boundary conditions: (i) constant flow rate at inlet: $Q(X=0) = 1$, and (ii) flow exiting at $P = 0$, which, using equation (3.23), corresponds to $H(X=1,T) = A(T)$.

We solve the nonlinear diffusion equation (3.28) subject to these initial and boundary conditions using the *LinearLUSolver* class in the Python-based *FiPy* package. *FiPy* employs the finite-volume method to discretize the governing equation over the computational mesh, resulting in a system of algebraic equations that is solved using LU factorization through *LinearLUSolver*. The computational domain $X \in [0,1]$ is discretized into 80 uniformly spaced cells, giving a grid size of $\Delta X = 1/80$. Time integration is performed using a uniform time step $\Delta T = 5 \times 10^{-3}$. At each time step, a maximum of 50 solver iterations is permitted, with a convergence tolerance of $10^{-4}$.

### *3.5. Asymptotic solution*

The governing eqn. (3.28) is a nonlinear diffusion equation, for which we seek an approximate solution using perturbation analysis. The nonlinearity arises from two contributions: the $H^3$ coefficient in first term and $(\frac{\partial H}{\partial X})^3$ in the second term of equation (3.28). In the dilute-polymer limit, the viscoelastic contribution is weak, therefore, $c_R^2 \varepsilon Wi^2 = \varepsilon Wi_{in}^2 \ll 1$, allowing $H(X,T)$ to be expanded as

$$H(X,T) = H_a + nH_b + n^2 H_c + O(n^3) \tag{3.29}$$

where, $n = \varepsilon Wi_{in}^2 \ll 1$. Substituting this expansion into the governing equation (3.28) and collecting terms of like order gives a hierarchy of governing equations at successive orders of $n$. These equations remain nonlinear because of the deformation of the compliant bounding walls; their detailed derivation is provided in Appendix B. To obtain tractable solutions, we therefore further expand each component, $H_a$, $H_b$, and $H_c$ in terms of $m(T) = \frac{B(T)}{A(T)} \ll 1$, which characterizes the deformation induced by the increase in fluid pressure as the channel walls swell. Solving the resulting set of equations subject to the appropriate initial and boundary conditions gives the following spatiotemporal evolution of the channel height:

$$H(X,T) = A(T) + m[(1 - X) - St(1 - \alpha)\frac{dA}{dT}(1 - X^2)]F_1 + m^2 A(T)F_2 \tag{3.30}$$

where $F_1(T)$ and $F_2(X,T)$ are given in Appendix B, together with the step-by-step derivation.

The first term in equation (3.30) represents the reduction in channel height due to swelling. The second term captures the effect of wall compliance at order $m$, with contributions from viscoelasticity through $F_1$, and solvent absorption through the term in the square bracket. The final term represents the combined effect of solvent absorption and wall compliance at order $m^2$. At the outlet, $X = 1$, the square-bracketed contribution in the second term and $F_2$ vanish, yielding $H(1,T) = A(T)$. This corresponds to the channel height determined solely by swelling, since the fluid pressure at the outlet is zero, $P(1,T) = 0$.

## 4. Results and Discussion

The coupled solution contains three inseparable elements: swelling & fluid-pressure-induced deformation of the bounding solid walls, selective solvent uptake altered concentration of dilute polymer solution, and resulting fluid rheology, which govern the spatiotemporal evolution of flow through the compliant microchannel. We therefore organise the results around these mechanisms rather than around isolated parameter effects. Table 1 summarizes the ranges of material and flow parameters relevant to microfluidic applications (Chang *et al.* 2022; Gervais *et al.* 2006; Hardy *et al.* 2009; Raj M *et al.* 2018).

| Parameters | Symbol | Values |
| --- | --- | --- |
| Length | $l$ | $1 - 10$ cm |
| Channel’s half-height | $h_{0f}$ | $50 - 500\ \mu$m |
| Solid’s thickness | $h_{0s}$ | $0.1 - 10$ mm |
| Flow rate per unit width | $q$ | $10^{-8} - 10^{-6}\ \mathrm{m^2/s}$ |
| Young’s Modulus | $E$ | $10 - 10^3$ kPa |
| Poisson’s Ratio | $\nu$ | $0.3 - 0.5$ |
| Swelling ratio | $\Delta_{s,\infty}/h_{0s}$ | $\sim 10^{-1}$ |
| Flow time scale | $t_f$ | $1 - 10^2$ s |
| Swelling time scale | $t_s$ | $10^1 - 10^3$ s |
| Extensibility parameter | $\varepsilon$ | $\sim 0.1$ |
| Characteristic relaxation time | $\lambda^*$ | $10^{-2} - 10^0$ s |
| Newtonian fluid viscosity | $\eta_0$ | $10^{-3}\ \mathrm{Pa \cdot s}$ |
| Polymer Diffusion coefficient | $D_p$ | $10^{-11} - 10^{-10}\ \mathrm{m^2/s}$ |

Table 1. Physical parameter ranges relevant to microfluidic applications.

The corresponding ranges of the relevant dimensionless parameters are summarized in table 2. These ranges define the parameter space explored in the following subsections and allow us to examine the competing effects of swelling-induced channel collapse, fluid-pressure-induced wall deformation, and variable rheology.

| Parameters | Symbol | Values |
| --- | --- | --- |
| Aspect ratio | $\epsilon = h_{0f}/l$ | $\sim 10^{-2}$ |
| Solid aspect ratio | $\epsilon_s = h_{0s}/l$ | $10^{-2}$ - $10^{-1}$ |
| Solid to channel height ratio | $\mathcal{r} = h_{0s}/h_{0f}$ | 1 - 10 |
| Collapse ratio | $\beta = \Delta_{s,\infty}/h_{0f}$ | 0.1 - 1 |
| Modified Reynolds Number | $Re = \epsilon Re^*$ | $10^{-4}$ - $10^{-2}$ |
| Strouhal number | $St$ | $10^{-1}$ - 1 |
| Fluid pressure scale | $p_0$ | $10^{-2}$ - 1 |
| Compliance parameter | $\varrho$ | $10^{-4}$ - $10^{-6}$ |
| Inlet concentration ratio | $c_R = c_{in}/c^*$ | $\sim 10^{-1}$ |
| Inlet viscoelastic parameter | $\varepsilon Wi_{in}^2$ | $10^{-5} - 10^{-3}$ |

Table 2. Ranges of non-dimensional parameters

The coupled effects of swelling, pressure-induced deformation, and variable fluid rheology are primarily characterized by the dimensionless parameters listed in table 2. The parameter ranges are chosen to retain dilute polymer conditions, small solid strain and weak-to-moderate nonlinear sPTT corrections while allowing substantial fluid-gap collapse.

We focus on collapse ratios $\beta$ close to $1$, while maintaining small deformation of the solid, $\frac{\Delta_{s,\infty}}{h_{0s}} = \beta/\mathcal{r} \sim 0.1$, such that the linear deformation model remains applicable. This parameter range allows the transition from swelling-dominated flow to flow increasingly governed by fluid-pressure-induced deformation to be examined. For dilute polymer solutions, we restrict the inlet concentration ratio to $c_R \lesssim 0.2$, consistent with the approximated linear dependence of the rheological properties on polymer concentration. The inlet Weissenberg number is restricted to $Wi_{in} \lesssim 10^{-1}$, thereby limiting $\varepsilon Wi_{in}^2 \sim O(10^{-5} - 10^{-3})$, ensuring that viscoelastic effects remain weak. No strict restriction is imposed on the Strouhal number; however, its practical range for microfluidic systems is $St \lesssim 1$.

## *4.1. Validation of Asymptotic Solution*

We first validate the asymptotic solution obtained using the linear perturbation procedure, given by equation (3.30), against the numerical solution of the governing nonlinear diffusion equation (3.28). Figure 2 shows the evolution of the channel height along the length at different times, normalized by the inlet height at corresponding times, $\overline{H}(X,T) = H(X,T)/H(0,T)$, for two cases: a Newtonian fluid and a viscoelastic fluid. Here, the overbar denotes normalization of the corresponding dimensionless quantity by its inlet value, at $X = 0$, at the same time $T$. The excellent agreement over the entire channel length and throughout the evolution demonstrates the quantitative accuracy of the asymptotic formulation over weak-compliance and weak-rheology limit.

At early times, figures 2(*a*) and 2(*b*) show that the channel height remains nearly uniform along the channel, indicating that deformation is dominated by swelling, while the fluid pressure remains relatively weak. As swelling progresses and the channel height decreases, the fluid pressure rises to maintain the inlet flow rate. Consequently, the channel height becomes larger near the inlet, where the pressure is highest, than near the outlet, where $P = 0$. This spatial variation in channel height develops progressively as the bounding solid swells. By $T \approx 5$, swelling is effectively saturated, and the channel height no longer exhibits significant temporal variation. The transition from swelling-dominated uniform deformation to spatially non-uniform deformation governed by fluid pressure is not universal, but depends on the relevant geometric and flow parameters $(\varrho, \beta, \mathcal{r})$, as established by Kumar & Chakraborty (2026b). The parameter range considered here overlaps with the broad range of microfluidic operating conditions.

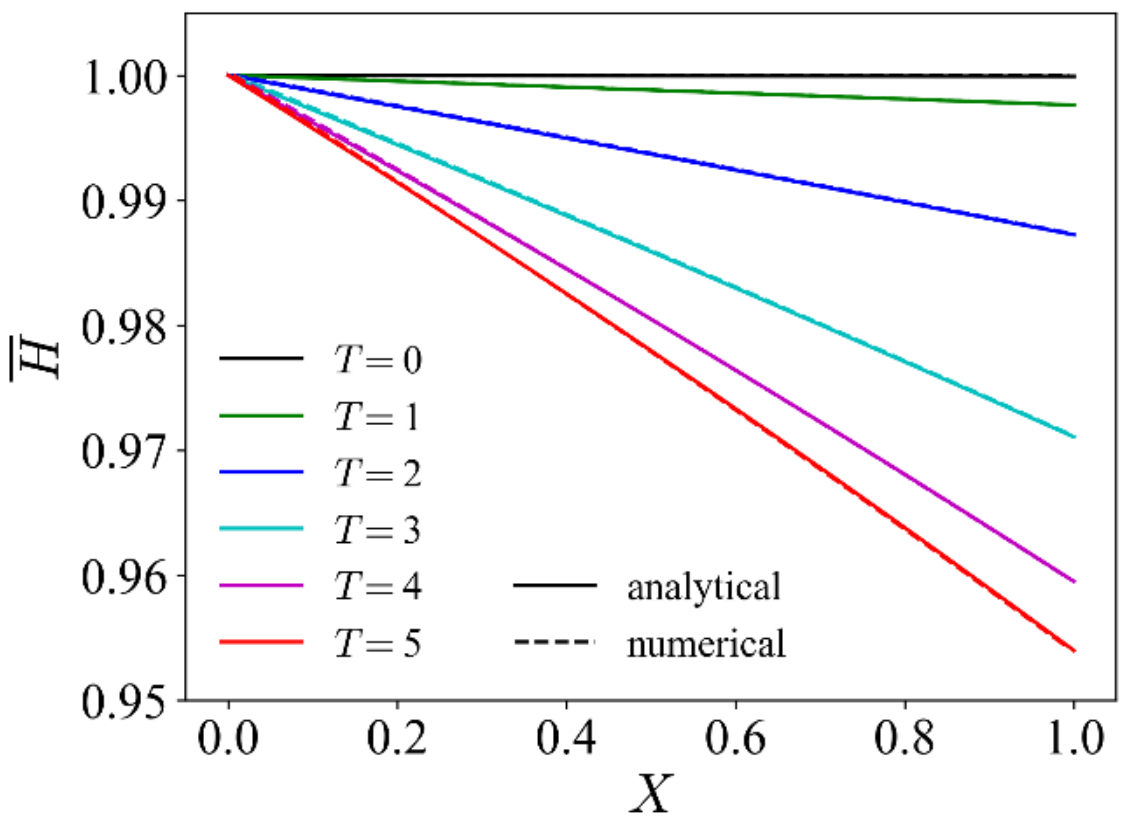

(a) Newtonian fluid

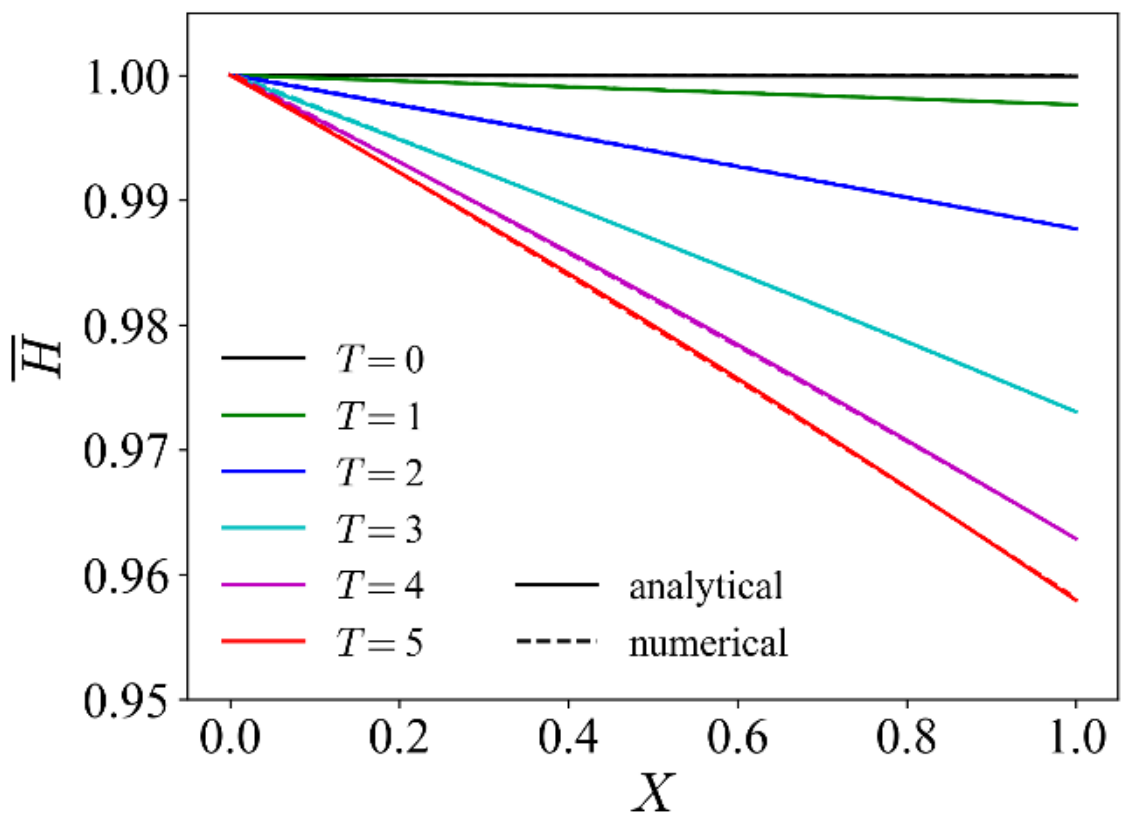

(b) Viscoelastic fluid

FIGURE 2. Comparison of the evolution of the scaled channel height, predicted by the numerical solution of the governing equation (3.28), shown by dotted lines, and the asymptotic solution given by equation (3.30), shown by solid lines, for (a) the Newtonian limiting case and (b) the sPTT fluid ($Wi_{in} = 1 \times 10^{-4}$). The growing axial non-uniformity reflects increasing pressure-driven wall deformation as the channel collapses. Parameters: $\beta = 0.8, \mathcal{r} = 8, \varrho = 6.6 \times 10^{-6}, c_R = 0.05$.

Although both fluids exhibit increasing spatial variation in channel height with time, the magnitude of spatial variation is larger for the Newtonian fluid than for the sPTT fluid. This difference arises from the shear-thinning behaviour of the viscoelastic fluid, which reduces the pressure required to maintain a given inlet flow rate and consequently weakens the spatial variation in channel height along the length.

## *4.2. Swelling-induced amplification of nonlinear rheology*

The importance of the nonlinear sPTT correction depends on the local shear rate and rheological properties, both of which evolve as the channel deforms during swelling. Figure 2 illustrates the resulting reduction in pressure-induced deformation profile $\overline{H}(X, T)$ due to shear thinning. As swelling reduces the channel height, the characteristic shear rate increases and the nonlinear contribution to the flux is amplified.

Figure 3(a) shows the effect of inlet rheological strength, by varying $\varepsilon Wi_{in}^2$, on the evolution of spatially varying channel height, for a fixed inlet concentration ratio $c_R = 0.1$. Increasing $\varepsilon Wi_{in}^2$ corresponds to a stronger shear thinning. Consequently, the inlet pressure required to maintain the prescribed flow rate decreases, resulting in a smaller spatial variation in channel height $\overline{H}(X, T)$. This is evident from the curves for larger $\varepsilon Wi_{in}^2$, which exhibit a larger scaled channel height, and hence reduced spatial variation in deformation. The difference between the curves also increases with time, as swelling proceeds, consistent with confinement amplifying an otherwise weak nonlinear correction. Thus, the evolving deformation can induce a transition from a response dominated by Newtonian-like behaviour at early times towards one increasingly influenced by fluid rheology.

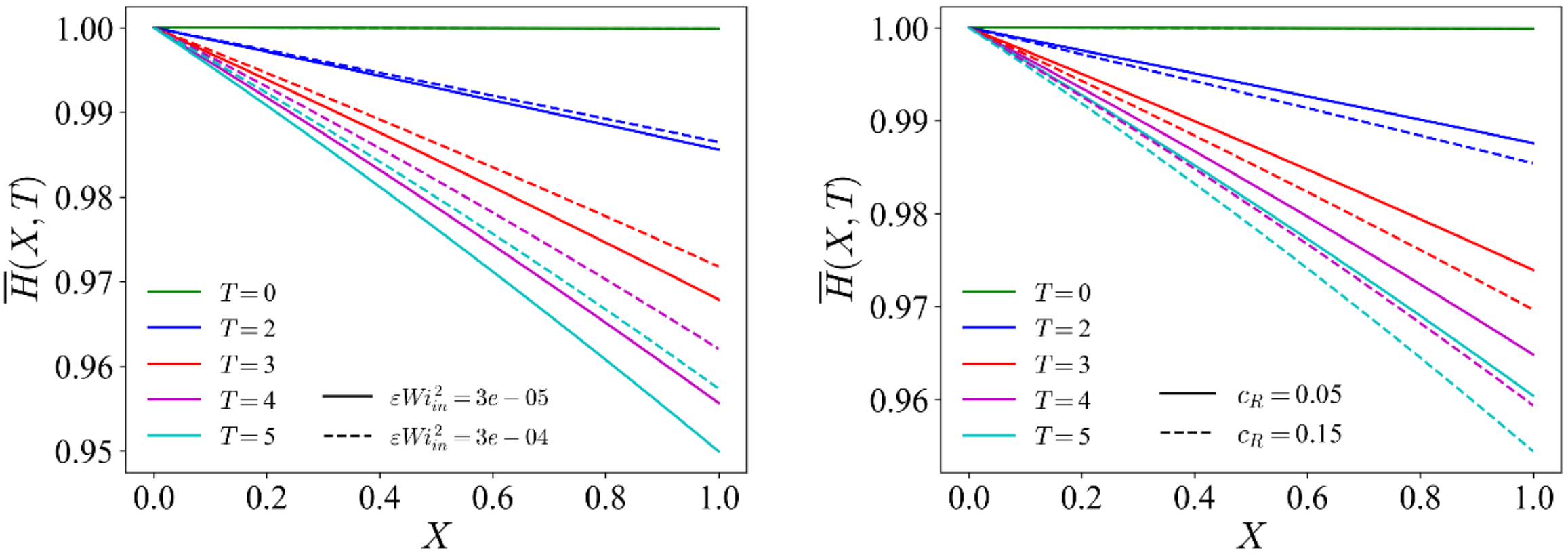

(a) $c_R = 0.1$

(b) $\varepsilon Wi_{in}^2 = 1 \times 10^{-4}$

FIGURE 3. Confinement-amplified rheological effects on channel deformation. (a) Evolution of channel height for different inlet nonlinear-rheology strengths, $\varepsilon Wi_{in}^2$, at fixed concentration ratio,

$c_R = 0.1$, and (b) evolution for different inlet polymer concentration ratios $c_R$, at fixed inlet rheological strength $\varepsilon Wi_{in}^2 = 1 \times 10^{-4}$. Parameters: $\beta = 0.8, \mathcal{r} = 8, \varrho = 6.6 \times 10^{-6}, e_2 = 2$.

In contrast, increasing the polymer concentration ratio, $c_R$, at fixed inlet rheological strength $\varepsilon Wi_{in}^2$, increases the viscosity of the polymer solution. A larger pressure is therefore required to maintain the same flow rate, leading to greater pressure-induced deformation of the channel. This behaviour is illustrated in figure 3(b), where increasing $c_R$ produces a larger decrease in channel height along the channel. The effect of polymer concentration also becomes more pronounced at later times, as progressive channel collapse increases the fluid pressure and amplifies the pressure-induced deformation. Thus confinement-amplified shear thinning and concentration-induced viscous resistance provide competing rheological influences on the compliant geometry.

The selective solvent uptake by the bounding solid introduces a second pathway by changing the polymer concentration along the channel. Because the wall absorbs solvent while retaining polymer, a local reduction in liquid flow rate enriches the remaining solution. The associated increase in viscosity and relaxation time generates a spatially and temporally varying constitutive state even though the inlet composition is fixed. Increasing the absorption ratio, $\alpha$, enhances the reduction in flow rate along the channel, thereby increasing the local polymer concentration relative to its inlet value: $\frac{c(X,T)}{c_{in}} = \frac{1}{Q}$.

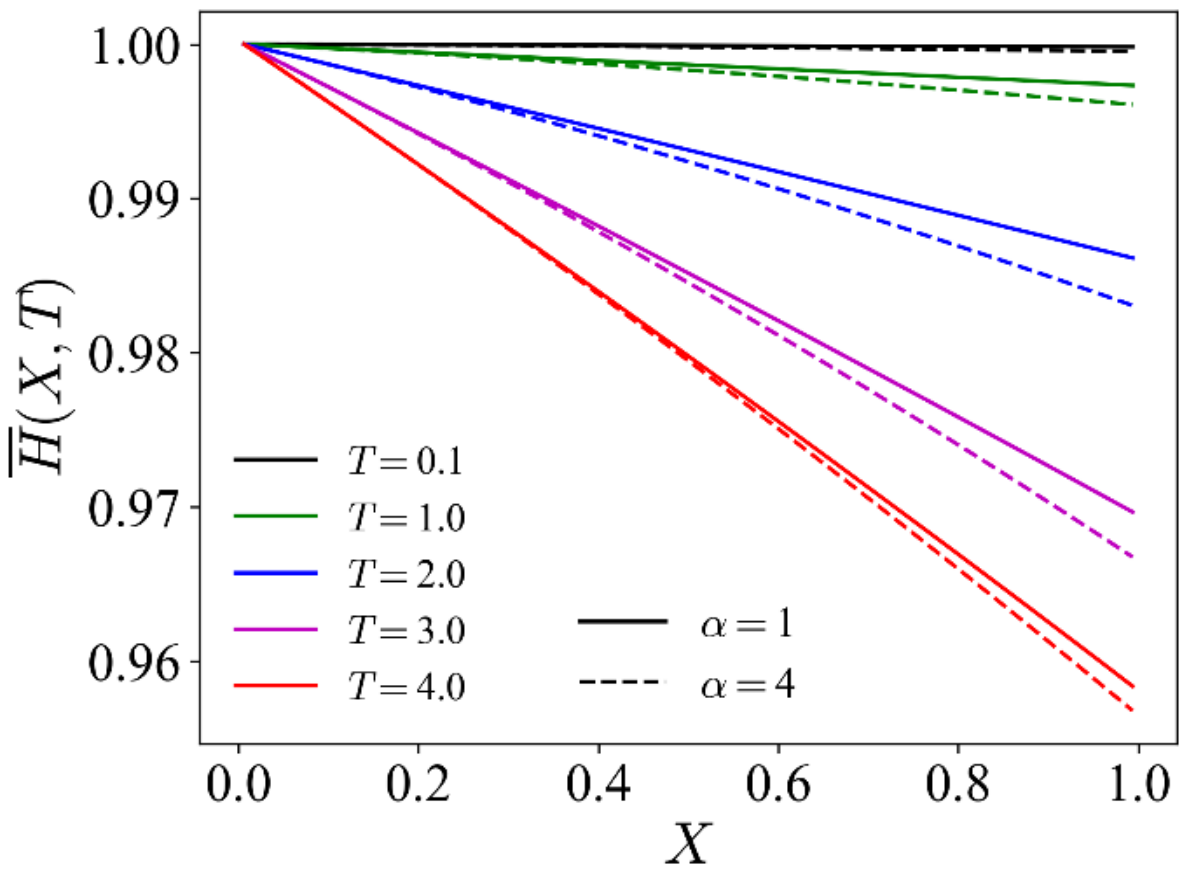

FIGURE 4. Effect of selective solvent absorption on the evolving channel deformation for the two absorption ratios- $\alpha = 1$ and $\alpha = 4$. The separation between the curves reflects the influence of absorption-induced changes in local polymer concentration and rheological properties. Parameters: $\beta = 0.8, \mathcal{r} = 8, \varrho = 6.6 \times 10^{-6}, e_2 = 1, c_R = 0.2, \varepsilon Wi_{in}^2 = 1 \times 10^{-4}$.

The absorption-mediated contribution has a temporal signature distinct from confinement amplification. At very early times, the solvent uptake is strong, but the hydrodynamic pressure is still too small for the altered rheology to produce a large deformation difference. At late times, the accumulated confinement is strong, but the swelling rate and hence solvent uptake approach zero. The influence of compositionally evolving rheology on deformation can therefore be largest at intermediate times. This evolution behaviour differs from the effects of viscoelasticity, $\varepsilon Wi_{in}^2$, and concentration ratio, $c_R$, whose influence becomes more prominent after substantial channel collapse, as swelling saturates.

### *4.3. Competition between swelling and fluid-pressure induced deformation*

The swelling-induced collapse of the bounding walls, solvent absorption, and spatial variation in channel height due to fluid pressure collectively govern the spatiotemporal evolution of the fluid velocity along the channel. The axial mean velocity reflects a competition between solvent-loss-induced reduction of liquid flow rate and acceleration caused by downstream narrowing. For a specific range of parameter range $(\varrho, \beta, \mathcal{r})$, the flow evolves from a swelling- and absorption-dominated regime, characterized by a nearly linear decrease in velocity along the channel, to a fluid-pressure-influenced regime in which the velocity increases nonlinearly along the flow direction (Kumar & Chakraborty 2026b), as shown in figure 5.

To illustrate the evolution of the spatial velocity variation along the channel, we consider the scaled cross-sectionally averaged velocity $\overline{V}_m(X,T) = V_m(X,T)/V_m(0,T)$, where $V_m(X,T)$ and $V_m(0,T)$ denote the cross-sectionally averaged velocities at an arbitrary location $X$ and at the inlet $(X = 0)$, respectively. At early times, the pressure is weak and solvent absorption dominates, so the liquid flow rate decreases downstream and the mean velocity correspondingly falls. As swelling proceeds, the absorption rate diminishes while pressure-induced deformation makes the channel wider near the inlet than near the outlet. Downstream narrowing then becomes the dominant effect and the mean velocity increases along the channel. The change of sign in the axial velocity gradient therefore marks a competition between compositional mass loss and geometrical acceleration.

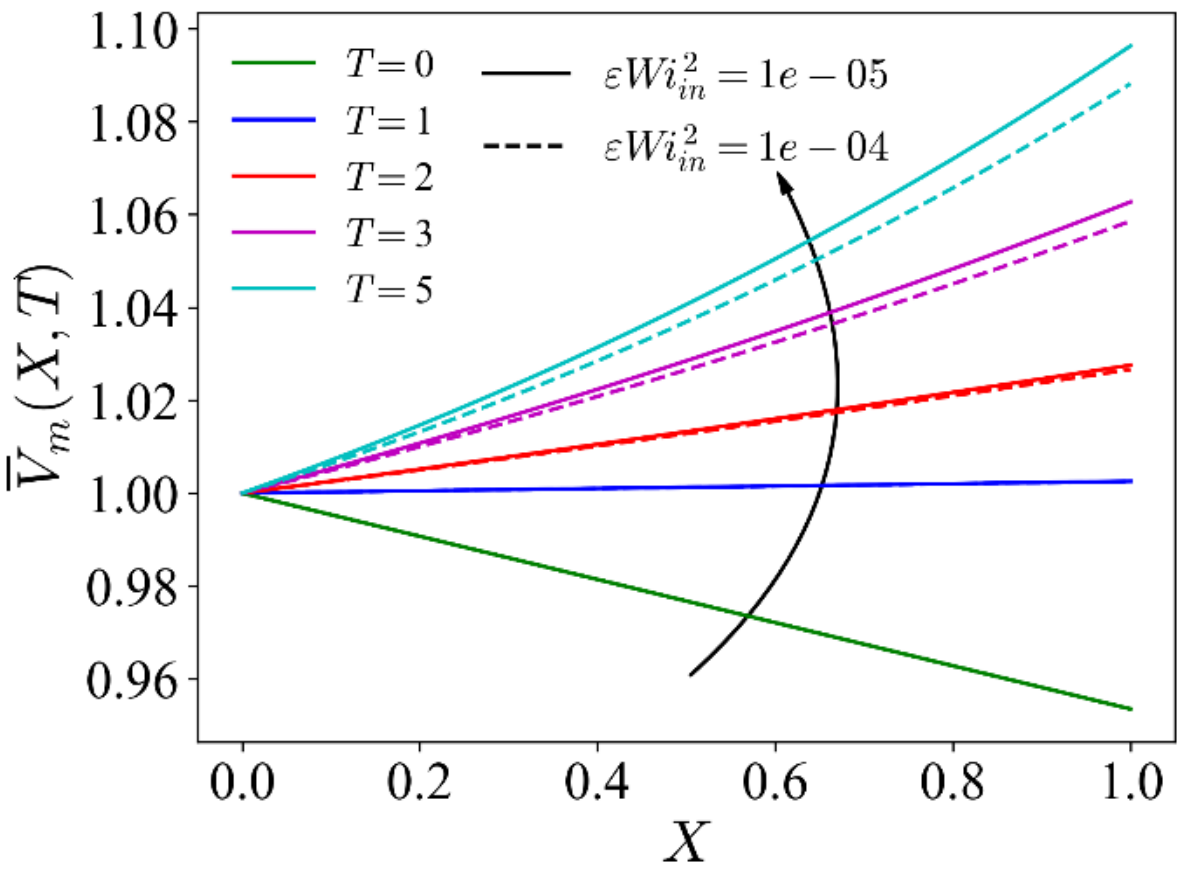

FIGURE 5. Evolution of the scaled cross-sectionally averaged velocity $\overline{V}_m(X,T) = V_m(X,T)/V_m(0,T)$ along the channel for different nonlinear-rheology strengths, characterized by $\varepsilon Wi_{in}^2$. Early downstream deceleration is controlled by solvent absorption, whereas later downstream acceleration reflects pressure-induced axial variation of the channel height. Parameters: $e_2 = 2, c_R = 0.1, \varrho = 1.3 \times 10^{-6}, \beta = 0.8, \mathcal{r} = 8, \alpha = 1.3$.

Increasing the nonlinear sPTT contribution weakens the late-time acceleration because shear thinning reduces the pressure and hence the axial variation of channel height. Consequently, increasing the viscoelastic parameter $\varepsilon Wi_{in}^2$, reduces the spatial variation in channel height (figure 3*a*) and, hence, weakens the increase in $\overline{V}_m(X,T)$ along the channel, as shown in figure 5. The early profiles remain close because the rheological correction is still weak before substantial confinement develops. As the channel progressively collapses and the pressure increases, the rheology effect strengthens, leading to a progressively weaker increase in mean velocity along the channel.

### *4.4. Regime of rheological evolution*

The preceding subsections demonstrate that the relative importance of viscoelasticity and absorption-induced variations in fluid rheology evolves during swelling. In particular, the viscoelastic effect can become increasingly pronounced at later times as the channel collapses, while solvent absorption can produce spatial and temporal variations in polymer concentration and, consequently, in the local rheological properties. These behaviours, however, are not universal and depend on the governing parameters. For sufficiently small $\varepsilon Wi_{in}^2$, the viscoelastic effect may remain weak even after substantial channel collapse and therefore have a negligible influence on the deformation and flow. Similarly, when the absorption strength is sufficiently small, the resulting variation in polymer concentration may be too weak to produce an appreciable change in the local rheology. We therefore identify three regimes of flow evolution: (i) a viscoelastic transition regime, in which viscoelastic shear-thinning becomes significant at later stages of swelling; (ii) an absorption regime, in which solvent absorption produces appreciable variations in the rheology; and (iii) an overlap regime, in which both effects are significant and the transition to viscoelastic flow occurs concurrently with spatiotemporally varying rheological properties.

Case A: Viscoelastic transition regime. In the viscoelastic transition regime, the flow initially exhibits predominantly Newtonian behaviour, while viscoelasticity becomes increasingly important as the channel collapses. Consequently, the channel height $\overline{H}(X, T \to \infty)$ deviates increasingly from the corresponding Newtonian solution at later times. To quantify this transition, we require the relative difference between the scaled channel height at the outlet $\overline{H}(1, T)$ and for the Newtonian limit case to exceed a prescribed threshold $\delta$. This criterion is expressed as:

$$\frac{\overline{H}(1,T)-\overline{H}_a(1,T)}{1-\overline{H}_a(1,T)} \geq \delta \tag{4.1}$$

where $\overline{H}_a$ denotes the scaled channel height for the Newtonian limiting case, obtained from equations (3.29) and (3.30) by setting $\varepsilon Wi_{in}^2 = 0$. As shown in figure 3, the influence of viscoelasticity increases as swelling progresses and the channel approaches its saturated state, ideally at $T \to \infty$. Evaluating the analytical expressions for $\overline{H}(X, T)$ and $\overline{H}_a(X, T)$ at $X = 1$ and $T \to \infty$, using $A(\infty) = 1 - \beta$, and $dA/dT = 0$, gives the condition:

$$\frac{\varepsilon Wi_{in}^2}{(1-\beta)^4} \geq \frac{1+\sqrt{1-6\delta}}{8.1} \tag{4.2}$$

which defines the parameter range in which the viscoelastic effect becomes sufficiently strong to produce an appreciable departure from Newtonian behaviour. This regime is represented by the blue region in figure 6.

Case B: Absorption regime. In the absorption regime, solvent absorption is sufficiently strong to produce an appreciable variation in flow rate along the channel and, consequently, in the local polymer concentration and fluid rheology. We characterize this regime by requiring the relative change in viscosity $\overline{\eta}$ induced by solvent absorption to exceed the prescribed threshold $\delta$. Using equation (3.21), this criterion can be written as:

$$\frac{e_2 c_R k}{1+e_2 c_R} \geq \delta \tag{4.3}$$

where $k = 2St(1-\alpha)\frac{dA}{dT}X$ accounts for the changes in flow, and therefore, polymer concentration along the channel. The absorption-induced variation in rheology, represented by $k$, is largest at the initial time, leading to $\frac{dA}{dT} = -\beta \mathcal{F}_n'(0)$, and $k$ attains its maximum value at the outlet, $X = 1$. Evaluating equation (4.3) at this limiting condition gives:

$$-2St(1-\alpha)\beta \mathcal{F}_n'(0) \geq \delta(1+\frac{1}{e_2 c_R}) \tag{4.4}$$

which defines the parameter range in which solvent absorption produces a significant variation in the fluid rheology. This regime is represented by the red region in figure 6.

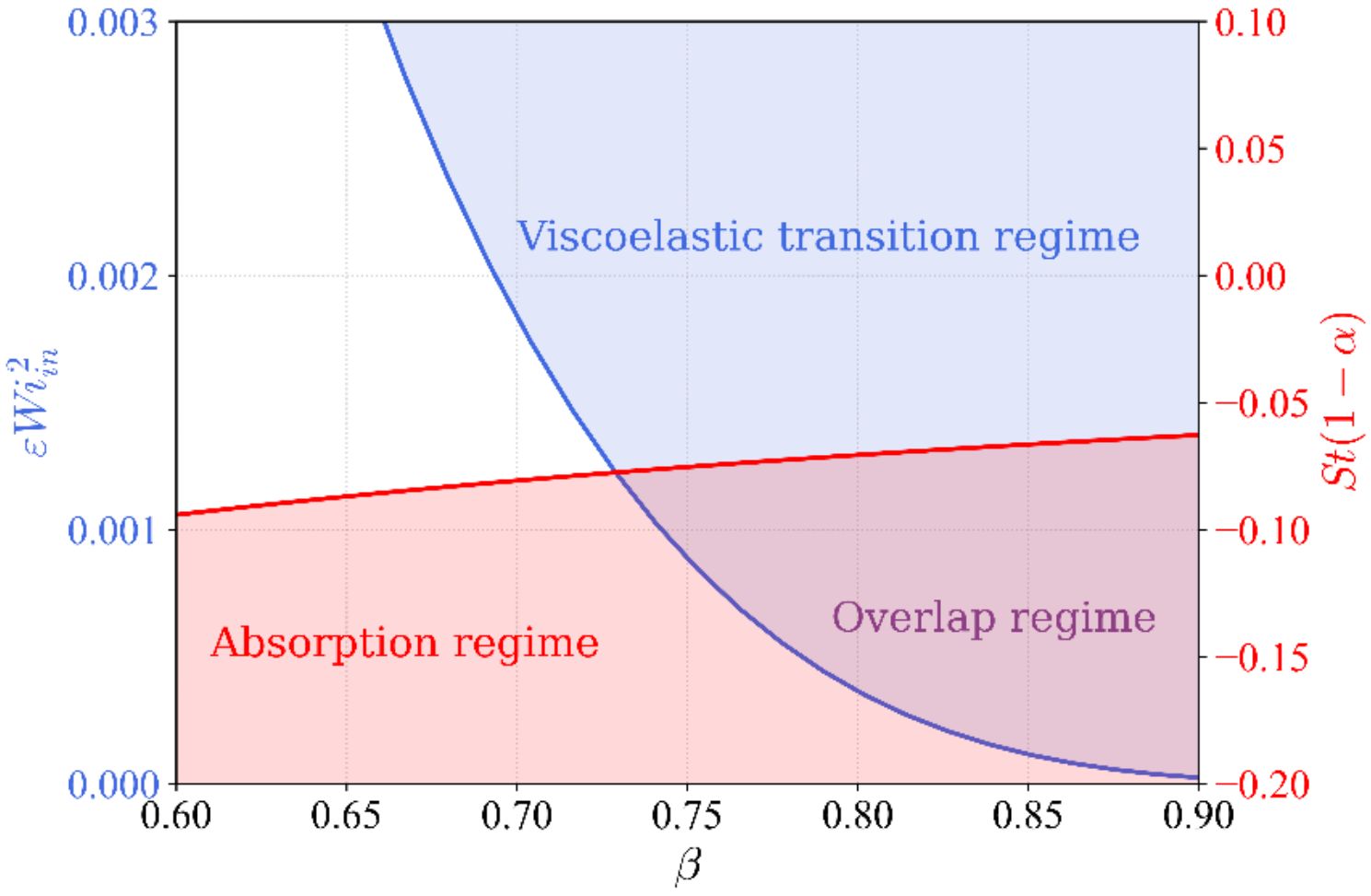

FIGURE 6. Mechanistic regime map for swelling-driven rheological evolution. The blue boundary denotes the confinement-amplified nonlinear-rheology threshold and the red boundary denotes the absorption-induced rheological-heterogeneity threshold for the indicated $\delta = 5\%$ criterion. Their overlap identifies conditions in which accumulated confinement and selective solvent uptake both influence the evolving rheological response. Parameters: $c_R = 0.1$ and $e_2 = 1$.

Case C: Overlap regime. The overlap regime corresponds to the intersection of the viscoelastic-transition and absorption regimes. In this parameter range, solvent absorption is sufficiently strong to modify the local rheological properties, while the overall viscoelastic strength simultaneously increases as the channel collapses. The flow therefore undergoes a transition from predominantly Newtonian behaviour at early times to viscoelastic behaviour at later times, with the rheological properties varying spatiotemporally throughout the evolution.

Figure 6 summarizes the resulting parameter-space classification. The parameter $\varepsilon Wi_{in}^2$ measures the inlet viscoelastic strength, and increases as the channel collapses. Consequently, increasing the collapse ratio, $\beta$, reduces the value of $\varepsilon Wi_{in}^2$ required for the flow to undergo a transition to the viscoelastic shear-thinning regime, as indicated by the blue curve. . Consequently, stronger swelling can make a fluid with a weak inlet nonlinear response dynamically sensitive to sPTT shear thinning at later times.

The $St(1-\alpha)$ versus $\beta$ boundary identifies the parameter range for which solvent absorption produces an appreciable variation in the flow and rheological properties for a given $\delta = 5\%$. The absorption-dominated region lies below the red curve because the magnitude of $St(1-\alpha)$ increases in the downward direction for $\alpha > 1$. The overlap of the two regions is the most strongly coupled state: swelling simultaneously amplifies shear thinning through confinement and generates spatially varying rheological properties through selective solvent uptake. The representative cases in figures 2 to 5 occupy different portions of this parameter space and illustrate the corresponding changes in deformation and flow. The state diagram therefore summarises a dynamical distinction between accumulated swelling and swelling rate. The former controls confinement amplification, while the latter controls compositional evolution. This separation is useful beyond the present geometry because it identifies which aspect of a swelling process - its attained deformation or its instantaneous uptake rate - controls a given rheological feedback.

## 5. Summary and Conclusions

In this paper, we have investigated the flow dynamics of a dilute polymer solution through a shallow rectangular microchannel under inlet flow-rate-controlled conditions. The channel is bounded by soft walls that swell upon selectively absorbing the solvent component of a dilute polymer solution, while retaining the polymer chains. The fluid rheology is described by the simplified Phan-Thien-Tanner (sPTT) constitutive model, with the rheological properties expressed as functions of the local polymer concentration below the critical overlap concentration $(c/c^* < 1)$. The deformation of the bounding solid results from the combined effects of swelling and fluid pressure, within the limit of small deformation relative to the solid-wall thickness. By coupling lubrication theory with selective solvent absorption, concentration-dependent rheology, and fluid-pressure-induced wall deformation, we develop a time-dependent mathematical framework for describing the evolution of the flow domain and flow field. The resulting formulation leads to a nonlinear diffusion equation governing the spatiotemporal evolution of the channel height. In the limits of small compliance parameter $(\varrho \ll 1)$ and weak viscoelastic strength $(\varepsilon Wi_{in}^2 \ll 1)$, we further obtain an asymptotic solution, which shows excellent agreement with numerical solutions of the nonlinear governing equation.

The central result is that swelling changes not only the flow geometry but also the dynamical importance of the fluid rheology. The geometry and constitutive state therefore cannot, in general, be treated as independent inputs. Two mechanisms have been found to be phenomenologically responsible behind the observed trends. First, accumulated swelling reduces the aperture and amplifies the nonlinear sPTT contribution, with a leading inverse-fourth-power sensitivity to the local channel height. An initially weak shear-thinning correction can therefore become dynamically important as confinement develops. Second, selective solvent uptake retains polymer in the liquid phase and generates concentration-dependent variations of viscosity and relaxation time. Unlike confinement amplification, this compositional pathway follows the swelling rate and is intrinsically transient. Both pathways feed back onto the compliant wall through the pressure field. Swelling-induced confinement raises hydraulic resistance and tends to increase pressure-supported opening. Shear thinning acts oppositely by lowering the pressure required to sustain the imposed flux, thereby reducing pressure-induced deformation. The smaller axial height variation of the sPTT fluid is thus a rheologically mediated modification of hydrodynamic loading rather than a direct elastic action of viscoelasticity on the wall.

The evolving axial flow field reflects a further competition between solvent loss and geometry. Absorption controls the early downstream decrease of mean velocity, whereas pressure-induced downstream narrowing produces acceleration after sufficient swelling. The regime map synthesises these effects by separating confinement-amplified nonlinear rheology from absorption-induced rheological heterogeneity and identifying the region in which both are significant. This leads to three distinct regimes in parameter space: a viscoelastic transition regime, in which the flow evolves from predominantly Newtonian behaviour at early times towards viscoelastic behaviour as the channel collapses; an absorption regime, in which solvent absorption produces appreciable variations in the flow and local rheological properties; and an overlap regime, in which both effects are significant. The boundaries between these regimes are governed by the viscoelastic strength $\varepsilon Wi_{in}^2$, collapse ratio $\beta$, and absorption strength $St(1-\alpha)$. The resulting regime map provides a criterion for identifying when swelling-induced strengthening of viscoelastic effects and absorption-induced variations in rheology are expected to influence the flow evolution significantly.

From a broader perspective, these results thus show that a responsive boundary can create the conditions that modify the constitutive response of the fluid flowing through it, while the altered rheology feeds back on that same boundary through the hydrodynamic pressure. The framework highlights how solvent transport, wall deformation, and evolving fluid rheology can interact to produce flow behaviour that cannot be captured by considering any of these effects independently. These results provide a theoretical basis for understanding and designing responsive microfluidic and bio-inspired flow systems involving swelling, compliant boundaries, with complex rheology fluids.

**Acknowledgements**. K.K. acknowledges the Ministry of Education, Government of India, for the Prime Minister’s Research Fellowship. S.C. acknowledges SERB, Department of Science and Technology, Government of India, for the Sir J.C. Bose National Fellowship.

**Declaration of interests.** The authors declare no conflict of interest.

## Appendix A. Polymer concentration variation in the channel

Using the continuity equation $\nabla \cdot \boldsymbol{v} = 0$, we first write the advection-diffusion equation in conservative form:

$$\frac{\partial (v_x c)}{\partial x} + \frac{\partial (v_y c)}{\partial y} = D_p \frac{\partial^2 c}{\partial x^2} + D_p \frac{\partial^2 c}{\partial y^2} \tag{A1}$$

Integrating across the half-height of the channel from the symmetry plane $y = 0$ to the moving wall $y = h(x,t)$ yields:

$$\int_0^h \frac{\partial (v_x c)}{\partial x} dy + \left[ v_y c \right]_0^h = D_p \int_0^h \frac{\partial^2 c}{\partial x^2} dy + D_p \left[ \frac{\partial c}{\partial y} \right]_0^h \tag{A2}$$

Applying Leibniz’s integral rule to the first term, and utilizing the symmetry conditions at the centreline ($v_y = 0$ and $\partial c/\partial y = 0$), the equation becomes:

$$\frac{\partial}{\partial x}\int_0^h v_x c dy - (v_x c)_{y=h}\frac{\partial h}{\partial x} + (v_y c)_{y=h} = D_p \int_0^h \frac{\partial^2 c}{\partial x^2} dy + D_p (\frac{\partial c}{\partial y})_{y=h} \tag{A3}$$

The bounding solid is impermeable to the large polymer chains. Therefore, the net normal flux of polymer across the moving, absorbing interface at $y = h(x,t)$ is identically zero. Kinematically, this no-penetration boundary condition cancels the evaluation terms at $y = h(x,t)$, i.e., net flux $= (v_y c)_{y=h} - D_p (\frac{\partial c}{\partial y})_{y=h} = 0$, along with no-slip, $v_{x(y=h)} = 0$, simplifying the equation (A3) to:

$$\frac{\partial}{\partial x}\int_0^h v_x c dy = D_p \int_0^h \frac{\partial^2 c}{\partial x^2} dy \tag{A4}$$

As shown earlier in equation (3.19), the transverse diffusion is sufficiently rapid compared to the swelling time scale, and hence the concentration homogenizes across the channel height, $c(x,y,t) \approx c(x,t)$. Therefore, we can simplify equation (A4) to-

$$\frac{\partial}{\partial x}\left(c \int_0^h v_x dy\right) = D_p h \frac{\partial^2 c}{\partial x^2} \tag{A5}$$

Recognizing that $\int_0^h v_x dy = q(x,t)/2$, and defining the Peclet number $Pe = \frac{v_0 h_{0f}}{D_p} \gg 1$, the axial diffusion term in equation A5 can is negligible. This yields:

$$\frac{\partial}{\partial x}(cq) \approx 0 \tag{A6}$$

Therefore, concentration at any axial location can be written using dimensionless flow rate as:

$$c(x,t) = c_{in}\frac{q_{in}}{q(x,t)} = c_{in}/Q(X,T) \tag{A7}$$

where we have used, $Q_{in} = 1$.

## Appendix B. Detailed analytical solution based on regular perturbation

The governing equation, given by eqn. (3.28) is solved by sequential perturbation, firstly expanding channel height $H(X,T)$ in terms of small viscoelasticity parameter $n = \varepsilon Wi_{in}^2 \ll 1$, as: $H(X,T) = H_a + nH_b + n^2 H_c + O(n^3)$, and again expanding each term- $H_a$, $H_b$ and $H_c$ in terms of $m = B(T)/A(T)$, as detailed below:

### *B.1. $O(n^0)$ solution*

Collecting terms of order $n^0$ yields the equation:

$$\frac{\partial}{\partial X}[\frac{2}{3}\frac{H_a^3}{1+e_2 c_R}\frac{1}{B}\frac{\partial H_a}{\partial X}] = 2St(1-\alpha)\frac{\partial H_a}{\partial T} \tag{B1}$$

subject to initial condition: $H_a(X,T=0) = 1$, and boundary conditions: (i) at inlet $X = 0, Q = -\frac{2}{3}\frac{H_a^3}{1+e_2 c_R}\frac{1}{B}\frac{\partial H_a}{\partial X} = 1$, and at the outlet $X = 1, H_a = A(T)$.

The eqn. (B1) still remains nonlinear and therefore, we further expand $\frac{H_a(X,T)}{A(T)} = 1 + mH_{a1}(X,T) + m^2H_{a2}(X,T) + O(m^3)$, where $m = \frac{B(T)}{A(T)} \ll 1$, since $\varrho \sim 10^{-4}$ as can be seen from table 2. Inserting this expansion in eqn. (B1) yields-

$$\frac{\partial}{\partial X}\left[\frac{2A^3}{3(1+e_2c_R)}\frac{\partial H_{a1}}{\partial X} + \frac{2mA^3}{3(1+e_2c_R)}\left(\frac{\partial H_{a2}}{\partial X} + 3H_{a1}\frac{\partial H_{a1}}{\partial X}\right)\right] = 2St(1-\alpha)\left[\frac{\partial A}{\partial T} + \frac{\partial}{\partial T}(mAH_{a1})\right] \tag{B2}$$

with inlet condition: at $X = 0, -\frac{2A^3}{3(1+e_2c_R)}\frac{\partial H_{a1}}{\partial X} - \frac{2mA^3}{3(1+e_2c_R)}\left(\frac{\partial H_{a2}}{\partial X} + 3H_{a1}\frac{\partial H_{a1}}{\partial X}\right) = 1$ and outlet condition: at $X = 1, H_{a1} = 0, H_{a2} = 0$.

Collecting terms of order $O(m^0)$ from eqn. (B2) along with boundary conditions yields-

$$\frac{\partial}{\partial X}\left[\frac{2A^3}{3(1+e_2c_R)}\frac{\partial H_{a1}}{\partial X}\right] = 2St(1-\alpha)\frac{\partial A}{\partial T} \tag{B3}$$

subject to conditions: $X = 0, -\frac{2A^3}{3(1+e_2c_R)}\frac{\partial H_{a1}}{\partial X} = 1$, and at the outlet, $X = 1, H_{a1} = 0$. Integrating eqn. (B3) with these boundary conditions yields $H_{a1}$:

$$H_{a1} = \frac{3(1+e_2c_R)}{2A^3}\left[(1-X) - St(1-\alpha)\frac{dA}{dT}(1-X^2)\right] \tag{B4}$$

Similarly, collecting terms of order $O(m^1)$ from eqn. (B2) along with the boundary conditions yields-

$$\frac{\partial}{\partial X}\left[\frac{2mA^3}{3(1+e_2c_R)}\left(\frac{\partial H_{a2}}{\partial X} + 3H_{a1}\frac{\partial H_{a1}}{\partial X}\right)\right] = 2St(1-\alpha)\frac{\partial(mAH_{a1})}{\partial T} \tag{B5}$$

with inlet condition: at $X = 0, \frac{\partial H_{a2}}{\partial X} + 3H_{a1}\frac{\partial H_{a1}}{\partial X} = 0$ and outlet condition: at $X = 1, H_{a2} = 0$. Upon solving eqn. (B5) using expression of $H_{a1}$ from eqn. (B4) yields-

$$\begin{aligned} H_{a2} = {} & -27\left(\frac{1+e_2c_R}{2A^3}\right)^2\left[\frac{1}{2} - X + \frac{X^2}{2}\right] - \frac{9St(1-\alpha)(1+e_2c_R)^2}{2BA^2}\frac{d}{dT}\left(\frac{B}{A^3}\right)\left(\frac{1}{3} - \frac{X^2}{2} + \frac{X^3}{6}\right) \\ & + 27\left(\frac{1+e_2c_R}{2A^3}\right)^2St(1-\alpha)\frac{dA}{dT}(1 - X - X^2 + X^3) \end{aligned} \tag{B6}$$

Using these expressions of $H_{a1}$ an $H_{a2}$, the $O(n^0)$ channel height is obtained: $H_a \approx A(T)[1 + mH_{a1} + m^2H_{a2}]$, accurate up to $O(m^2)$ .

## *B.2. $O(n^1)$ solution*

The governing equation at order $O(n^1)$ is given by-

$$\frac{\partial}{\partial X}\left[\frac{2}{3B(1+e_2c_R)}\left\{H_a^3\frac{\partial H_b}{\partial X} + 3H_bH_a^2\frac{\partial H_a}{\partial X}\right\} + \frac{4(1+2k)}{5B^3(1+e_2c_R)^3}H_a^5\left(\frac{\partial H_a}{\partial X}\right)^3\right] = 2St(1-\alpha)\frac{\partial H_b}{\partial T} \tag{B7}$$

subject initial condition: $H_b(X, T = 0) = 0$

Using this initial condition, we expand $H_b = 0 + mH_{b1} + O(m^2)$, which, along with the expansion of $H_a$, yields the leading order equation-

$$\frac{\partial}{\partial X}\left[\frac{2A^2}{3(1+e_2c_R)}\frac{\partial H_{b1}}{\partial X} + \frac{4(1+2k)A^5}{5(1+e_2c_R)^3}\left(\frac{\partial H_{a1}}{\partial X}\right)^3\right] = 0 \tag{B8}$$

subject to inlet condition: $\frac{2A^2}{3(1+e_2c_R)}\frac{\partial H_{b1}}{\partial X}+\frac{4(1+2k)A^5}{5(1+e_2c_R)^3}\left(\frac{\partial H_{a1}}{\partial X}\right)^3=0$ at $X=0$, and outlet condition: $H_{b1}=0$ at $X=1$. Solving eqn. (B8), using expression of $H_{a1}$ from eqn. (B4), yields-

$$H_{b1}=\frac{81(1+e_2c_R)}{20A^6}\left[St(1-\alpha)\frac{dA}{dT}(1-X^2)-(1-X)\right] \tag{B9}$$

Therefore, $O(n^0)$ channel height is obtained as $H_b\approx mH_{b1}$, accurate up to $O(m)$.

### *B.3. $O(n^2)$ solution*

The governing equation at order $O(n^2)$ is given by-

$$\begin{aligned}&\frac{\partial}{\partial X}\Big[\frac{2}{3B(1+e_2c_R)}\Big(H_a^3\frac{\partial H_c}{\partial X}+3H_a^2H_b\frac{\partial H_b}{\partial X}+3H_a^2H_c\frac{\partial H_a}{\partial X}+3H_aH_b^2\frac{\partial H_a}{\partial X}\Big)+\\&\quad\frac{4(1+2k)}{5B^3(1+e_2c_R)^3}\Big(3H_a^5\frac{\partial H_b}{\partial X}\Big(\frac{\partial H_a}{\partial X}\Big)^2+5H_a^4H_b\Big(\frac{\partial H_a}{\partial X}\Big)^3\Big)\Big]=2St(1-\alpha)\frac{\partial H_c}{\partial T}\end{aligned} \tag{B10}$$

subject to initial condition: $H_c(X,T=0)=0$. Similar to earlier laid expansions, we expand $H_c=0+mH_{c1}+O(m^2)$, and insert the relations for $H_a$ and $H_b$ obtained in previous sub-sections, yielding the leading order equation $O(m^1)$-

$$\frac{\partial}{\partial X}\left[\frac{2A^2}{3(1+e_2c_R)}\frac{\partial H_{c1}}{\partial X}+\frac{12(1+2k)A^4}{5(1+e_2c_R)^3}\left(\frac{\partial H_{b1}}{\partial X}\right)\left(\frac{\partial H_{a1}}{\partial X}\right)^2\right]=0 \tag{B11}$$

subject to inlet condition: $\frac{2A^2}{3(1+e_2c_R)}\frac{\partial H_{c1}}{\partial X}+\frac{12(1+2k)A^4}{5(1+e_2c_R)^3}\left(\frac{\partial H_{b1}}{\partial X}\right)\left(\frac{\partial H_{a1}}{\partial X}\right)^2=0$ at $X=0$, and outlet condition: $H_{c1}=0$ at $X=1$. Solving eqn. (B11), upon inserting relations for $H_{a1}$ and $H_{b1}$ from eqns. (B4) and (B9), respectively, yields-

$$H_{c1}=\frac{6561(1+e_2c_R)}{200A^{10}}\left[(1-X)-St(1-\alpha)\frac{dA}{dT}(1-X^2)\right] \tag{B12}$$

Using these the relations, the spatiotemporally varying channel height can be written as-

$$H(X,T)=A(T)+m\left[(1-X)-St(1-\alpha)\frac{dA}{dT}(1-X^2)\right]F_1+m^2A(T)F_2 \tag{B13}$$

where,

$$F_1(T)=\frac{3(1+e_2c_R)}{2A^2}-n\frac{81(1+e_2c_R)}{20A^6}+n^2\frac{6561(1+e_2c_R)}{400A^{10}} \tag{B14}$$

$$\begin{aligned}F_2(X,T)=&-27\left(\frac{1+e_2c_R}{2A^3}\right)^2\left(\frac{1}{2}-X+\frac{X^2}{2}\right)-\frac{9St(1-\alpha)(1+e_2c_R)^3}{2BA^2}\frac{d}{dT}\left(\frac{B}{A^3}\right)\left(\frac{1}{3}-\frac{X^2}{2}+\frac{X^3}{6}\right)+\\&27\left(\frac{1+e_2c_R}{2A^3}\right)^2St(1-\alpha)\frac{dA}{dT}(1-X-X^2+X^3)\end{aligned} \tag{B15}$$